\PassOptionsToPackage{hyphens}{url}
\documentclass[sigconf, nonacm]{acmart}
\setcopyright{none}
\usepackage{tikz}
\usetikzlibrary{arrows.meta,positioning,calc,patterns,decorations.pathreplacing}
\usepackage{textcomp}
\usepackage{array}
\usepackage{xspace}
\hypersetup{pdfauthor={},pdftitle={Concolic End-to-end Error Budgeting for Fault-Tolerant Quantum Hamiltonian Simulation}}
\definecolor{darkgreen}{rgb}{0,0.5,0}
\long\def\comment#1{}

\newcommand{\Mo}{CU\xspace}
\newcommand{\Mol}{concolic unitary\xspace}
\newcommand{\Mt}{CG\xspace}
\newcommand{\Mtl}{concolic global\xspace}
\newcommand{\B}{S\xspace}
\newcommand{\Bl}{static\xspace}
\newcommand{\sB}{searched-S\xspace}
\newcommand{\sMo}{searched-CU\xspace}
\newcommand{\sMt}{searched-CG\xspace}
\newcommand{\eacc}{\epsilon_{\mathrm{acceptable}}}
\newcommand{\estat}{\epsilon_{\mathrm{statistic}}}
\newcommand{\etrot}{\epsilon_{\mathrm{trotter}}}
\newcommand{\esyn}{\epsilon_{\mathrm{synthesis}}}
\newcommand{\emagic}{\epsilon_{\mathrm{magic}}}

\begin{document}
\title{Concolic End-to-end Error Budgeting for Fault-Tolerant Quantum Hamiltonian Simulation}

\author{Zirui Li}
\authornote{Both authors contributed equally to this research.}
\email{ zirui.li@rutgers.edu}
\affiliation{
  \institution{ \small Rutgers University}
  \country{USA}
}

\author{Chenxuan Li}
\authornotemark[1]
\email{ cli10@caltech.edu}
\affiliation{%
  \institution{\small Caltech}
  \country{USA}
}

\author{Eddy Zhang}
\email{eddy.zhengzhang@cs.rutgers.edu}
\affiliation{%
  \institution{\small Rutgers University}
  \country{USA}
}

\author{Costin Iancu}
\email{cciancu@lbl.gov}
\affiliation{%
  \institution{\small Lawrence~Berkeley~National~Laboratory}
  \country{USA}
}

\begin{abstract}
{\it Hamiltonian time evolution simulation is a leading application of fault-tolerant quantum computers, but the executed program is several approximations away from the domain physics. Existing compiler workflows typically assign a static unitary approximation error budget per compilation layer. This paper proposes a novel, dynamic end-to-end error budgeting approach spanning sampling, Trotterization, Clifford+$T$ synthesis and the fault-tolerant configuration (code distance and magic-state factories). We introduce three techniques: 1) bounding unitary together with observable error; 2) concolic error budgeting; 3) compiler techniques to satisfy concolic budgets. Domain science is concerned with the precision of the program observable rather than the unitary approximation error: tracking them together, with the Trotter error budgeted directly at the observable for the task's own initial state, allows for coarser approximation budgets. {\it Concolic} budgeting introduces a mix of {\it conc}rete and symb{\it olic} error tracking: adding a step of concrete process error evaluation can tighten overall compiler error estimation, so that the same accuracy target is met by a cheaper program. Compared with the existing per-stage static error allocation, we observe more than $70\times$ lower total execution cost (space-time volume times number of shots) on each of nine types of Hamiltonians.}

\end{abstract}

\maketitle

\section{Introduction}
\label{sec:introduction}

A quantum computer simulates a physical system by applying the unitary
$e^{-iHt}$ to a prepared state and then measuring an observable. The
program it executes is an approximation of the target process unitary,
with error introduced across multiple disjoint generation and
optimization stages.  Compilation workflows face the dual challenge of managing the error budget
across four disjoint stages (Trotter, continuous gate
optimization, fault-tolerant (FT) gate synthesis and optimization, system and $T$
injection configuration), while maximizing performance (low gate count, low space-time execution volume).

\begin{figure}[t]
 \centering \begin{tikzpicture}[x=1pt,y=1pt,
 sum/.style={draw=inkblack,line width=.5pt,dash pattern=on 2.2pt off 1.4pt},
 trotfill/.style={draw=none,fill=trotblue,fill opacity=.45},
 synthfill/.style={draw=none,fill=synthpale,fill opacity=.45},
 magicfill/.style={draw=none,fill=magicpale,fill opacity=.45},
 trotedge/.style={draw=edgeblue,line width=.5pt},
 synthedge/.style={draw=synthgreen,line width=.5pt},
 magicedge/.style={draw=blockred,line width=.5pt},
 hop/.style={-{Stealth[length=3pt,width=2.4pt]},line width=.6pt,shorten <=1.4pt,shorten >=1.6pt},
 gatehop/.style={-{Stealth[length=2.6pt,width=2.2pt]},draw=synthgreen,line width=.6pt,shorten <=1.4pt,shorten >=1.5pt},
 head/.style={font=\scriptsize\itshape,inner sep=0pt,text=edgeblue},
 small/.style={font=\scriptsize,inner sep=0pt,text=inkblack},
 tag/.style={font=\scriptsize\bfseries,inner sep=0pt,text=inkblack}]
\definecolor{edgeblue}{HTML}{34536D}
\definecolor{trotblue}{HTML}{D3E0EC}
\definecolor{blockred}{HTML}{A23B2A}
\definecolor{synthgreen}{HTML}{3B7A57}
\definecolor{synthpale}{HTML}{DDEEE4}
\definecolor{magicpale}{HTML}{F3DEDA}
\definecolor{inkblack}{HTML}{1F2A36}
\def\rad{28}\def\bshift{124}
\path[use as bounding box] (-28.3,-43.5) rectangle (208.3,50.5);
\coordinate (A0) at (0,0);
\coordinate (A1) at (\rad,0);
\coordinate (Ag) at (1.5*\rad,0);
\coordinate (A2) at (2*\rad,0);
\coordinate (A3) at (3*\rad,0);
\path[trotfill] (A0) circle[radius=\rad];
\path[synthfill] (A1) circle[radius=\rad];
\path[magicfill] (A2) circle[radius=\rad];
\draw[trotedge] (A0) circle[radius=\rad];
\draw[synthedge] (A1) circle[radius=\rad];
\draw[magicedge] (A2) circle[radius=\rad];
\draw[sum] (-23:3*\rad) arc[start angle=-23,end angle=23,radius=3*\rad];
\draw[hop,draw=edgeblue,shorten <=2.2pt] (A0) -- (A1);
\draw[gatehop] (A1) -- (Ag);
\draw[gatehop] (Ag) -- (A2);
\draw[hop,draw=blockred,shorten >=2.3pt] (A2) -- (A3);
\fill[inkblack] (A0) circle[radius=2];
\fill[inkblack] (A1) circle[radius=1.1];
\fill[synthgreen] (Ag) circle[radius=.9];
\fill[inkblack] (A2) circle[radius=1.1];
\fill[blockred] (A3) circle[radius=2];
\node[small,text=edgeblue,anchor=base] at (-2,32) {Trotter};
\node[small,text=synthgreen,anchor=base] at (\rad,32) {synthesis};
\node[small,text=blockred,anchor=base] at (2*\rad+2,32) {magic};
\node[tag,anchor=base west] at (-\rad,44.5) {(a)};
\node[head,anchor=base west] at (-\rad+11,44.5) {symbolic bounds: \Bl\B};
\begin{scope}[xshift=\bshift]
 \coordinate (B0) at (0,0);
 \coordinate (B1) at (8.5,0);
 \coordinate (Bg) at ($(B1)+(52:10.1)$);
 \coordinate (B2) at ($(Bg)+(-52:10.1)$);
 \coordinate (B3) at ($(B2)+(\rad,0)$);
 \path[trotfill] (B0) circle[radius=\rad];
 \path[synthfill] (B1) circle[radius=\rad];
 \path[magicfill] (B2) circle[radius=\rad];
 \draw[trotedge] (B0) circle[radius=\rad];
 \draw[synthedge] (B1) circle[radius=\rad];
 \draw[magicedge] (B2) circle[radius=\rad];
 \draw[sum] (-23:3*\rad) arc[start angle=-23,end angle=23,radius=3*\rad];
 \draw[hop,draw=edgeblue,-{Stealth[length=2.4pt,width=2pt]},shorten <=2.2pt,shorten >=1.3pt] (B0) -- (B1);
 \draw[gatehop] (B1) -- (Bg);
 \draw[gatehop] (Bg) -- (B2);
 \draw[hop,draw=blockred,shorten >=2.3pt] (B2) -- (B3);
 \fill[inkblack] (B0) circle[radius=2];
 \fill[inkblack] (B1) circle[radius=1.1];
 \fill[synthgreen] (Bg) circle[radius=.9];
 \fill[inkblack] (B2) circle[radius=1.1];
 \fill[blockred] (B3) circle[radius=2];
 \draw[{Stealth[length=2.6pt,width=2.2pt]}-{Stealth[length=2.6pt,width=2.2pt]},draw=inkblack,line width=.4pt,shorten <=3pt,shorten >=.5pt] (B3) -- (3*\rad,0);
 \node[small,anchor=base] at (66.5,3.5) {slack};
 \node[small,anchor=base] at (66.5,-8) {for a};
 \node[small,anchor=base] at (66.5,-16) {cheaper};
 \node[small,anchor=base] at (66.5,-24) {circuit};
 \node[tag,anchor=base west] at (-\rad,44.5) {(b)};
 \node[head,anchor=base west] at (-\rad+11,44.5) {same circuit, concrete errors: \Mt};
\end{scope}
\fill[inkblack] (-24,-38.6) circle[radius=2];
\node[small,anchor=base west] at (-19.5,-41) {exact evolution};
\fill[blockred] (42.1,-38.6) circle[radius=2];
\node[small,anchor=base west] at (46.6,-41) {physical circuit, at worst};
\draw[sum] (129,-38.6) -- (142,-38.6);
\node[small,anchor=base west] at (145,-41) {sum of the three budgets};
\end{tikzpicture}%
 \caption{Why budgets add: the triangle inequality (not to scale; sampling not drawn). Arrows are errors at the observable; a radius is a layer's budget. (a)~Worst case: every error fills its budget, all aligned. (b)~By simulation, the Trotter error is far smaller and two gates' synthesis errors are smaller and misaligned (\Mo: synthesis only); the magic bound is kept.\label{fig:triangle-inequality}}
\end{figure}
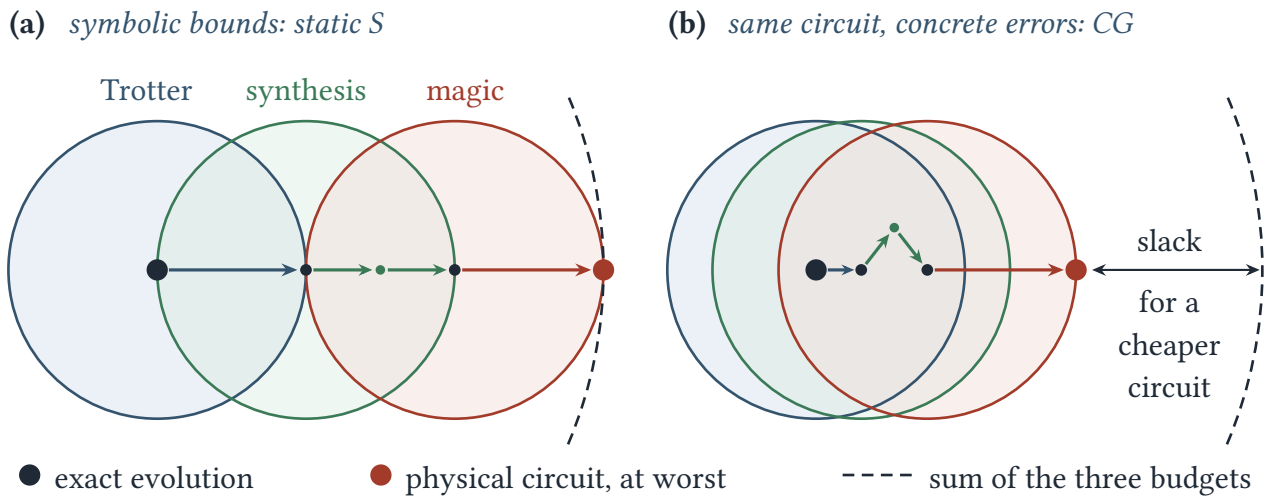

Currently, error is  statically~\cite{alonsolinaje2025quantumcompilationframeworkdata,beverland2022assessing,qiskit2024} assigned  between compilation
workflow stages, and it is separately tracked at each stage using sound symbolic
formulae, as depicted in
Fig.~\ref{fig:triangle-inequality}(a). The user error target provides an
upper bound for the sum of errors introduced at each stage. Within a
stage, the per stage budget is evenly distributed between the sources
of errors, e.g. continuous rotations, $T$ states etc. (Fig.~\ref{fig:budget-hierarchy}).
In this paper, we introduce a dynamic error budgeting approach for the
end-to-end compilation of Hamiltonian simulation: the per mechanism
budgets are adjusted back and forth depending on the end-to-end system
behavior. Our approach is based on two observations.

First, currently  synthesis
error is expressed and tracked in unitary distance, such as spectral norm~\cite{mikeike} or Frobenius norm, while magic error is assessed
using $T$ state fidelity~\cite{litinski2019distillation} etc. The effect on the observable error caused by the unitary error is barely studied. However, {\it unitary error, like spectral norm,
provides the upper bound of the final quantum state error across all possible inputs and observable
error is not necessarily correlated with that bound}. Our
compilation approach provides sound observable error bounds and it
uses an optimization that constrains both unitary and
observable error: the tighter error bound leads to more efficient circuit implementations
and resource estimations.

Second, observable and unitary error can be {\it symbolically} bounded. Our observation is that {\it the concrete execution or compilation error is much smaller than any symbolic bound.} Childs et al.~\cite{childs2019trotter} introduce symbolic unitary error bounds for Hamiltonian simulation: observed execution error is much smaller.  The unitary synthesis error is symbolically
bounded~\cite{ensemble,bqskit,mikeike} by the sum of the individual sources of  errors
(e.g. $R_Z$ error). State-of-the-art FT optimization and
synthesis techniques have limited scalability: optimal single-qubit $R_Z$
synthesis~\cite{ross2014synthesis} and $U_3$
synthesis~\cite{morisaki,weidenCyclosynth}, or multi-qubit
synthesis~\cite{weiden2025highprecisionmultiqubitclifford+t,synthetiq}. Adding up small individual error sources  provides a loose upper bound on the concrete synthesis error. 
In this paper we introduce {\it concolic}\footnote{The term is borrowed
from the concolic testing~\cite{concolic} technique  developed for classical
programs. Later, community at large started using the term {\it dynamic} program evaluation. } error bounding, which combines concrete and symbolic error estimation techniques. For observables, the idea is to predict observable error based on concrete executions of problem instances. For unitary error, the idea is to decouple synthesis scaling limitations from circuit simulation scaling limitations: synthesis is limited to few-qubit unitaries while classical circuit simulation that builds the unitary is limited to $\approx 14$ qubits on a single GPU. As illustrated in Fig.~\ref{fig:triangle-inequality}(b) simulation leads to tighter error bounds, as well as  more resource efficient circuits. 

Our methodology compiles Hamiltonian simulation against an error budget
from the observable down to the magic-state factories, and makes several 
contributions.

\begin{enumerate}
\item A unified accuracy model for complete simulation tasks. We establish an end-to-end accuracy framework that connects trotterization approximation error, gate-synthesis error, stochastic logical faults, and finite-shot sampling uncertainty directly to the accuracy and confidence of the final answer.

\item Concolic unitary and observable error estimation at the Trotter and synthesis stages.  Concolic unitary error estimation is generic and it can be trivially implemented in any compiler. Concolic observable estimation predicts observable error for large systems based on the execution of small systems.

\item Techniques for dynamic end-to-end error budgeting in an FT compiler. Multiple program versions with different error estimations are generated at each compilation stage, and an inter-stage allocation algorithm minimizes the execution cost under the error budget.

\end{enumerate}

We implement the compilation workflow shown in Fig.~\ref{fig:compilation-workflow} using the BQSKit~\cite{bqskit}
synthesis infrastructure and evaluate its performance on nine
Hamiltonian evolution problems described in Section~\ref{sec:benchmarks}.
We compare our results against the state-of-the-art static approach~\cite{alonsolinaje2025quantumcompilationframeworkdata,beverland2022assessing,qiskit2024}  (\B) which
independently certifies the Trotter stage by the bound on the term
order as given, synthesizes every target under one uniform tolerance
and certifies the step by the sum of the requests, and serves every
$T$ gate from one factory class at one quantum error correction (QEC) code distance. We consider
two dynamic methods using concolic bounding independently at each layer: {\Mol (\Mo)}~uses symbolic observable bounds at Trotter level and concolic unitary error estimation at the synthesis and the FT level; {\Mtl (\Mt)}~uses concolic observable and unitary bounds at the Trotter and synthesis layers. By default a workflow splits the error budget equally between the layers; the prefix ``searched-'' marks its variant that searches this split globally.  \Mo~generalizes across all Hamiltonians and inputs while \Mt can be applied to the situations where the observable error can be inferred from small scale runs.

Results indicate that {\sMt}~lowers the total execution cost of \B by at least $70\times$ on each of nine types of Hamiltonians at 12 qubits ({$142\times$ in geometric mean}). Under the equal split, \Mt gains $21.6\times$ in geometric mean, mainly through the fewer Trotter steps of the concolic observable estimate; the global budget search adds $6.6\times$ through fewer shots. Standalone, the generic combination \Mo of symbolic observable error estimation with concolic unitary error estimation  reduces the execution cost  $1.24\times$ at 12 qubits, and $8.1\times$ with the global budget search.

The rest of this paper is structured as follows. Section~\ref{sec:motivation} describes the compilation workflow and its error budget, Section~\ref{sec:coneb} concolic error bounding, Section~\ref{sec:impl} the implementation of the workflows \B, \Mo, \Mt, \sMo, and \sMt. Section~\ref{sec:evaluation} presents the evaluation, Section~\ref{sec:disc} the discussion and Section~\ref{sec:related} the related work.

\section{Compiling Hamiltonian Time Evolution}
\label{sec:motivation}

\begin{figure}[t]
 \centering
 \includegraphics[width=\columnwidth]{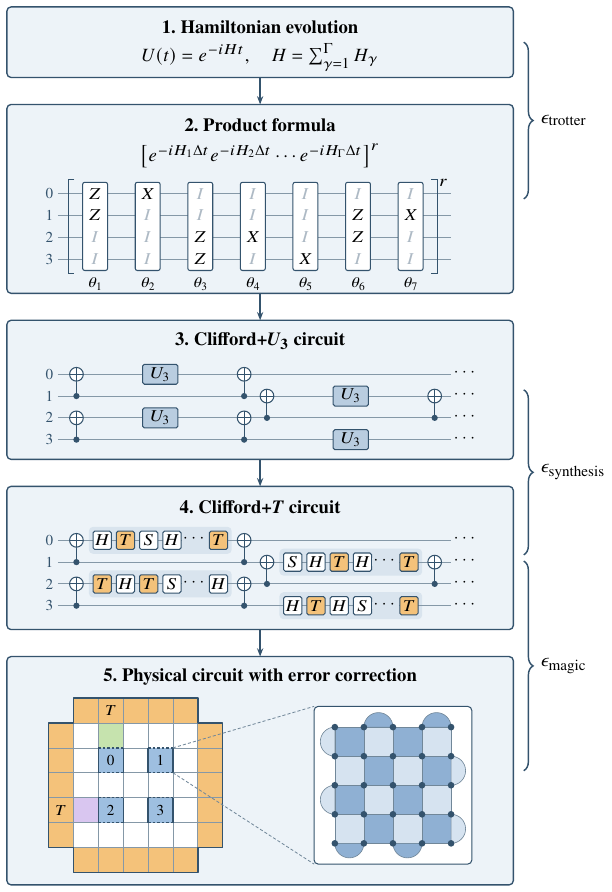}
 \caption{Compilation workflow, shown for one step of a 4-qubit transverse-field Ising model (TFIM), and the error each transition adds (braces). Box~2 shows a first-order step, repeated $r$ times.}
 \label{fig:compilation-workflow}
\end{figure}

The goal is to simulate the time evolution $U(t)=e^{-iHt}$ of a Hamiltonian $H=\sum_{\gamma=1}^{\Gamma}H_\gamma$, where each term $H_\gamma$ is a Pauli string (a tensor product of $X$, $Y$, $Z$ and identity on the qubits) times a real coefficient, and $t$ is the simulated time. Users provide  an initial state, an observable $O$ to measure at the end, and a target accuracy. The end goal is to estimate the expectation value $\langle\psi|e^{iHt}\,O\,e^{-iHt}|\psi\rangle$ of $O$ at time $t$, where $|\psi\rangle$ is the initial state. The compiler's job is to turn this specification into a physical circuit, through a sequence of approximations and fault-tolerant implementation choices. Fig.~\ref{fig:compilation-workflow} shows the typical  compilation stages: the Hamiltonian, a Trotter product formula, a Clifford+$U_3$ circuit, a Clifford+$T$ fault-tolerant circuit, and a physical circuit. Each of the transitions makes compilation choices and, in general, introduces an error. The challenge is to provide an optimal program while maintaining the requested accuracy. 

\paragraph{Hamiltonian to product formula}
Because some of the terms $H_\gamma$ do not commute, $e^{-iHt}$ is not the product of the individual $e^{-iH_\gamma t}$. A product formula approximates it anyway: take a short step $\Delta t=t/r$, apply the terms one after another within the step, and repeat the step $r$ times. The compiler chooses the term order and the step count $r$; the formula order $p$ is a further choice. The first-order step is
\begin{equation}
 \begin{aligned}
 S_1(\Delta t)
 &= e^{-iH_1\Delta t}e^{-iH_2\Delta t}\cdots
   e^{-iH_\Gamma\Delta t},\\
 U_{\mathrm{PF}}&=S_1(t/r)^r.
 \end{aligned}
 \label{eq:product-formula}
\end{equation}
Higher-order formulas replace $S_1$ by a longer, symmetric sequence of exponentials whose error shrinks faster with $\Delta t$. The difference between $U(t)$ and $U_{\mathrm{PF}}$ is the \emph{Trotter error}. More steps make each step shorter and the error smaller, but every step is a sequence of rotations that must be compiled, so the cost grows with $r$. Commutator-based analyses give a proven upper bound on the Trotter error that depends on the Hamiltonian, the formula order and the term order~\cite{childs2019trotter}, shown in Section~\ref{sec:conob} together with the step count it implies, Eq.~\eqref{eq:step-count}.

\paragraph{Product formula to Clifford+$U_3$} Each Hamiltonian term $H_\gamma$ is a Pauli string $P$ times a coefficient, so each exponential in a step has the form $e^{-i\theta P}$. 
Each term $e^{-i\theta P}$  has an exact circuit: Clifford gates that map $P$ onto a single $R_Z$. Some compilers (Kernpiler and Non-Clifford Fusion~\cite{decker2025kernpiler,li2025fusion}) can synthesize several non-commuting $P$s together and map them onto a single $U_3$.
These circuits can be further optimized at the cost of increased approximation: for example, BQSKit~\cite{bqskit,qgo,patel2021robustresourceefficientquantum,pkb} re-synthesizes small blocks numerically into CNOT and $U_3$ gates with a configurable tolerance. Such approximation contributes to the error budget, but in this paper we perform exact synthesis, so this compilation stage introduces no error. 

\paragraph{Clifford+$U_3$ to Clifford+$T$}
An FT computer executes a discrete gate set, therefore continuous rotations must be approximated by a sequence of Clifford and $T$ gates. The goal at this stage is to minimize the count of expensive $T$ operations: resources increase logarithmically with the inverse of approximation error.  {\tt gridsynth}~\cite{ross2014synthesis} does this for $R_Z$ rotations, and {\tt cyclosynth}~\cite{weidenCyclosynth} directly for general $U_3$ gates. The output is a Clifford+$T$ circuit. The approximation errors contribute to $\esyn$.

\paragraph{Clifford+$T$ to a physical circuit}

The logical circuit is mapped onto an error-correcting code and a hardware architecture: a code distance, a layout of the logical qubits, a schedule of operations and the ancillary resources, for the surface code typically lattice-surgery schedules and magic-state factories~\cite{litinski2018surface}. The main source of error at this stage, denoted as $\emagic$, is the $T$ gates, which consume imperfect magic states. The total error introduced at this stage is the sum of the errors of each $T$ state and of the lattice-surgery steps (Eq.~\eqref{eq:logical-sum}). The circuit can be configured to guarantee low error, at the expense of more qubits or longer execution time.

\paragraph{Sampling at the end}
Beyond compilation, the physical circuit is run many times. Each run, called a \emph{shot}, ends with a measurement of $O$ and returns one random outcome. The average of the outcomes estimates the expectation value of $O$ in the circuit's output state. More shots reduce the variance of this average. Enough shots keep the deviation due to sampling within $\estat$ with high confidence.

\subsection{One Error Budget, Many Error Sources}
\label{sec:problem-definition}

Each compilation stage for a Hamiltonian time evolution circuit introduces error; users need to provide an acceptable error threshold, which accounts for the errors introduced throughout the whole pipeline:
\begin{equation}
\eacc \geq \estat + \etrot + \esyn + \emagic
 \label{eq:error-cost}
\end{equation}

Compilers need to minimize the total physical resource cost of obtaining the end result (observable):
\begin{equation}
 \mathcal{C}
 = \underbrace{Q_{\mathrm{phys}}\,\tau}_{\text{space-time volume per shot}}
   \times N_{\mathrm{shots}}.
 \label{eq:physical-cost}
\end{equation}
Here $Q_{\mathrm{phys}}$ is the number of physical qubits reserved for one execution, $\tau$ is the wall-clock duration of that execution, counted in code cycles, and $N_{\mathrm{shots}}$ is how many times execution is repeated. The product $Q_{\mathrm{phys}}\tau$ is the \emph{space-time volume} of one shot: how many physical qubits, for how long.

\begin{figure}[t]
 \centering \resizebox{\columnwidth}{!}{\begin{tikzpicture}[x=1pt,y=1pt,
 seg/.style={draw=edgeblue,fill=stageblue,line width=.5pt},
 stat/.style={seg,fill=mergeblue},
 wedge/.style={fill=wedgeblue,draw=none},
 box/.style={draw=edgeblue,fill=white,line width=.5pt},
 err/.style={fill=edgeblue,draw=none},
 errred/.style={fill=blockred,draw=none},
 lbl/.style={font=\footnotesize,inner sep=0pt,text=inkblack},
 head/.style={font=\scriptsize\itshape,inner sep=0pt,text=edgeblue},
 small/.style={font=\scriptsize,inner sep=0pt,text=inkblack},
 fus/.style={font=\scriptsize,inner sep=0pt,text=blockred},
 tick/.style={draw=blockred,line width=.6pt},
 ttick/.style={draw=edgeblue,line width=.4pt,dash pattern=on 1pt off .6pt}]
\definecolor{stageblue}{HTML}{EDF3F8}%
\definecolor{edgeblue}{HTML}{34536D}%
\definecolor{mergeblue}{HTML}{B9CDE0}%
\definecolor{wedgeblue}{HTML}{DCE6EF}%
\definecolor{blockred}{HTML}{A23B2A}%
\definecolor{inkblack}{HTML}{1F2A36}%
\node[head,anchor=base west] at (0,-4.8) {the task's budget $\eacc$: sampling, Trotter and circuit share it (Eq.~\ref{eq:total-budget})};
\fill[wedge] (76,-41) -- (133,-41) -- (64,-57) -- (0,-57) -- cycle;%
\fill[wedge] (133,-41) -- (243,-41) -- (243,-57) -- (98,-57) -- cycle;%
\draw[stat] (0,-9) rectangle (76,-38);
\draw[seg] (76,-9) rectangle (133,-38);
\draw[seg] (133,-9) rectangle (243,-38);
\node[lbl,anchor=base] at (38,-16.2) {sampling};
\node[lbl,anchor=base] at (38,-24.9) {$\estat$};
\node[small,anchor=base] at (38,-33.2) {shots $\propto 1/\estat^{2}$};
\node[lbl,anchor=base] at (104.5,-16.2) {Trotter};
\node[lbl,anchor=base] at (104.5,-24.9) {$\etrot$};
\node[small,anchor=base] at (104.5,-33.2) {observable level};
\node[lbl,anchor=base] at (188,-16.2) {circuit};
\node[lbl,anchor=base] at (188,-24.9) {$2\lVert O\rVert(\esyn+\emagic)$};
\node[small,anchor=base] at (188,-33.2) {unitary level};
\node[head,anchor=base west] at (0,-63.2) {the Trotter budget $\etrot$:};
\node[head,anchor=base west] at (0,-72.2) {symbolic or concolic};
\foreach \i in {0,...,7} {
  \draw[box] ({\i*8},-76.4) rectangle ({(\i+1)*8},-89.4);
  \fill[err] ({\i*8+0.7},-77.1) rectangle ({\i*8+0.7+0.3*(8-1.4)},-88.7);}
\node[small,anchor=base west] at (0,-98.4) {\B{}, \Mo: symbolic bound, $r$ steps,};
\node[small,anchor=base west] at (0,-108.4) {$2\lVert O\rVert\,r\,C_p\,\Delta t^{p+1}$ (Eq.~\ref{eq:step-count})};
\draw[box] (0,-114) rectangle (64,-127);
\fill[err] (0.7,-114.7) rectangle ({0.7+0.82*(64-1.4)},-126.3);
\draw[ttick] ({0.7+0.9*(64-1.4)},-114.7) -- ({0.7+0.9*(64-1.4)},-126.3);
\node[small,text=edgeblue,anchor=base] at (60.6,-122.4) {$\zeta$};
\node[small,anchor=base west] at (0,-136) {\Mt: concolic estimate};
\node[small,anchor=base west] at (0,-146) {$E_N(r)\le\zeta\,\etrot$ (Eq.~\ref{eq:r-need})};
\node[head,anchor=base west] at (98,-63.2) {the circuit budget: synthesis and};
\node[head,anchor=base west] at (98,-72.2) {magic errors add (Fig.~\ref{fig:triangle-inequality})};
\fill[wedge] (98,-98.9) -- (170.5,-98.9) -- (160,-110.9) -- (98,-110.9) -- cycle;%
\fill[wedge] (170.5,-98.9) -- (243,-98.9) -- (243,-110.9) -- (166,-110.9) -- cycle;%
\draw[seg] (98,-76.4) rectangle (170.5,-95.9);
\draw[seg] (170.5,-76.4) rectangle (243,-95.9);
\node[lbl,anchor=base] at (134.25,-83.6) {synthesis};
\node[lbl,anchor=base] at (134.25,-92.3) {$\esyn$};
\node[lbl,anchor=base] at (206.75,-83.6) {magic};
\node[lbl,anchor=base] at (206.75,-92.3) {$\emagic$};
\draw[tick] (98,-74.4) -- (98,-97.9);%
\node[fus,anchor=base west] at (99.5,-104.5) {};
\node[head,anchor=base west] at (98,-117.1) {inside a layer: the pieces' errors add again};
\foreach \xa/\xb/\f in {98/115.5/0.61,115.5/121.86/0.30,121.86/137.75/0.47,137.75/144.11/0.68,144.11/160/0.82} {
  \draw[box] (\xa,-121.3) rectangle (\xb,-134.3);
  \fill[err] ({\xa+0.7},-122) rectangle ({\xa+0.7+\f*(\xb-\xa-1.4)},-133.6);}
\node[small,anchor=base] at (129,-143.3) {blocks of one step};
\node[small,anchor=base] at (129,-153.3) {$r\sum_j e_j$, concolic};
\node[small,anchor=base] at (129,-163.3) {(Eq.~\ref{eq:block-sum})};
\foreach \i/\c/\f in {0/err/0.37,1/errred/0.60,2/err/0.37,3/err/0.37,4/errred/0.60,5/err/0.37,6/errred/0.60,
                      7/err/0.37,8/err/0.37,9/err/0.37,10/errred/0.60,11/err/0.37,12/err/0.37,13/errred/0.60} {
  \draw[box] ({166+\i*5.5},-121.3) rectangle ({166+(\i+1)*5.5},-134.3);
  \fill[\c] ({166+\i*5.5+0.7},-122) rectangle ({166+\i*5.5+0.7+\f*(5.5-1.4)},-133.6);}
\node[small,anchor=base] at (204.5,-143.3) {$N_T$ magic states, $N_{\mathrm{LS}}$ steps};
\node[small,anchor=base] at (204.5,-153.3) {$\sum_i p_{T,i}+N_{\mathrm{LS}}p_{\mathrm{LS}}$};
\node[small,anchor=base] at (204.5,-163.3) {(Eq.~\ref{eq:logical-sum})};
\draw[box] (0,-171) rectangle (10,-178.5);
\fill[err] (0.7,-171.7) rectangle (3.5,-177.8);
\node[small,anchor=base west] at (13,-176.5) {a piece's budget; fill: its bound or concrete error; gap: slack};
\fill[errred] (0.7,-181.2) rectangle (3.5,-187.3);
\node[small,anchor=base west] at (13,-186) {a cheaper, noisier magic state (factory mix)};
\end{tikzpicture}%
}%
 \caption{One budget, split and split again. The acceptable error is shared by the sampling, Trotter, synthesis and magic layers; inside a layer the pieces' errors add again.}
 \label{fig:budget-hierarchy}
\end{figure}
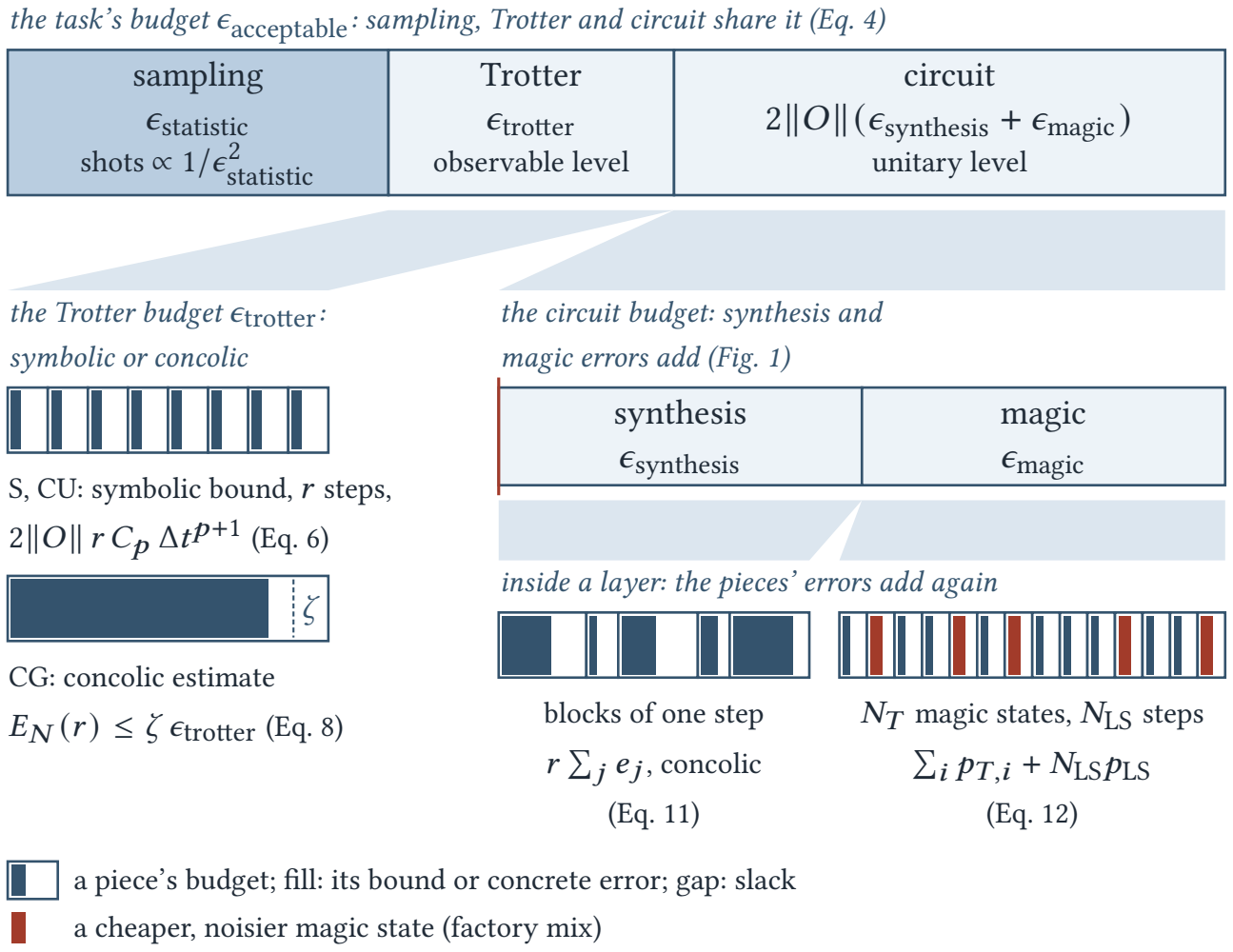

It helps to think of $\eacc$ as a
budget. Each stage spends a fractional part, and the shares must sum to no
more than the total budget (Fig.~\ref{fig:budget-hierarchy}). Stages have different error constraints; different error constraints in different stages cause different resource contributions, hence compilers need to solve a complex constrained optimization problem.
Tightening the Trotter budget means more Trotter steps,
and the step count grows as a power of the inverse budget. Tightening
the synthesis budget only lengthens each $T$ sequence by a few gates,
and tightening the magic budget only raises the code distance by one
or two, both logarithmic effects. Moreover, the stages are not
independent: an extra Trotter step adds rotations, each rotation needs
its own synthesis, each synthesis adds $T$ gates, each $T$ gate needs
a magic state and a slice of the magic budget.

Equations ~\eqref{eq:error-cost} and~\eqref{eq:physical-cost} capture the central trade-off of this paper. A cheap circuit (few Trotter steps, coarse synthesis, a small code distance) has a small per-shot volume but a less accurate output state, so the sampling error must be driven lower to compensate, which takes more shots; an expensive, accurate circuit leaves more room for sampling error and needs fewer shots. Circuit accuracy and sampling accuracy compete for the same budget, and the cheapest way to meet the target need not give them equal shares.

\section{Concolic Error Bounding}
\label{sec:coneb}
State-of-the-art compilation approaches have the user define an acceptable unitary error, while the downstream compilation workflow statically splits this between compiler stages, as well as within a single stage. Our approach is based on two observations:
\begin{enumerate}
\item Users care about circuit observable error, while they are forced
  to provide unitary error bounds to compilers. Unitary error provides
  a loose upper bound on observable error: tightening this bound may
  lead to more efficient circuits. Thus, we extend the whole
  compilation workflow to jointly account for unitary and observable
  error.
\item Concrete error observed is lower than
  symbolic bounds. While theory~\cite{childs2019trotter} provides upper unitary error bounds for Trotterization, a method that
  extrapolates error from concrete executions may tighten these. Compilation stages beyond Trotterization have to split the whole circuit into synthesizable unitaries and synthesize each small unitary within a synthesis error, e.g. single-qubit $R_Z$ synthesis by Clifford+$T$. Formally, the total circuit error is bounded by the
  sum of the individual errors.  The granularity of these synthesis error
  sources is limited to unitaries of one to about five qubits by the known
  synthesis algorithms~\cite{ross2014synthesis,weidenCyclosynth,weiden2025highprecisionmultiqubitclifford+t,synthetiq}. On
  the other hand, this is an artificial limitation to get the concrete synthesis error of the whole circuit unitary. Compilers have
  access to the whole circuit and can compute error bounds limited only
  by the largest unitary that can be held in memory.  Currently this
  limit is roughly 14 qubits on a GPU. Thus we partition circuits to estimate error on blocks larger than the synthesis targets, leading to tighter error bounds and better resource usage.

\end{enumerate}

This section shows how the error of each layer is estimated. The Trotter and synthesis layers each have two estimates: a symbolic bound, computed from the formula or the gate list alone, and a concolic one, which adds a concrete computation on the circuit (Figs.~\ref{fig:trotter-estimates} and~\ref{fig:synthesis-estimates}). \B uses the two symbolic bounds. \Mo replaces the symbolic synthesis bound with the concolic one, and \Mt also replaces the symbolic Trotter bound with the concolic estimate. The concolic synthesis bound is still a proven bound; the concolic Trotter estimate is the concrete error up to 14 qubits and an estimate above (Section~\ref{sec:state-dependent}). The magic layer has one symbolic bound, used by all three. Section~\ref{sec:impl} splits the budget based on these estimates.

\subsection{Estimating Observable and Trotter Error}
\label{sec:conob}

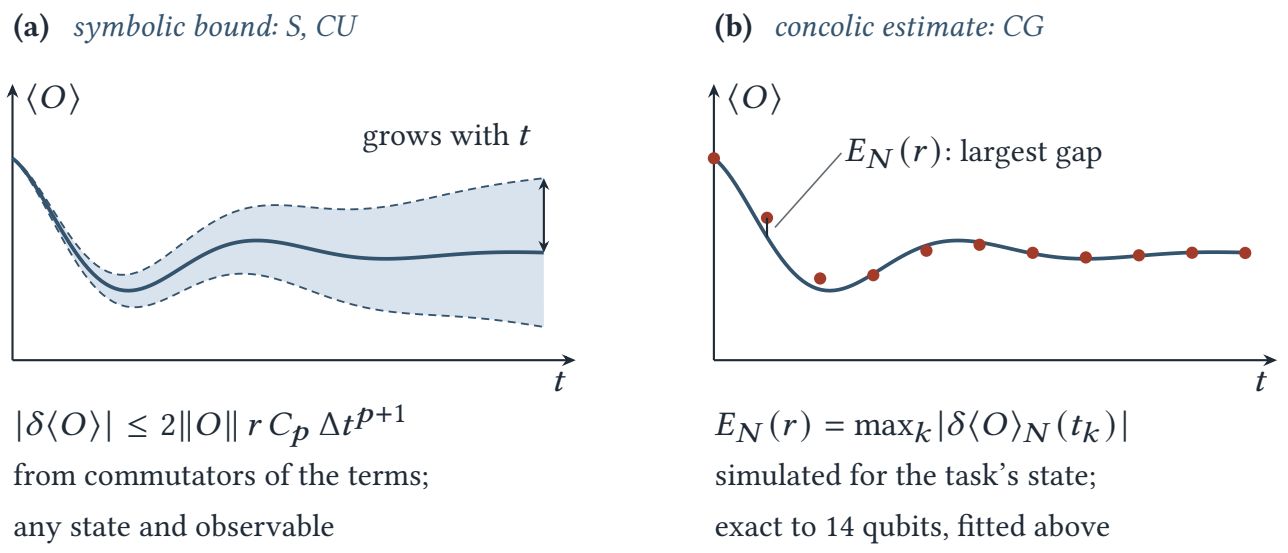
\begin{figure}[t]
 \centering \begin{tikzpicture}[x=1pt,y=1pt,
 declare function={f(\t)=0.35+0.45*exp(-\t/1.2)*cos(2.6*\t r);
                   g(\t)=0.16*sin(2.2*\t r)*exp(-\t/1.1);},
 axis/.style={draw=inkblack,line width=.4pt},
 exact/.style={draw=edgeblue,line width=.7pt},
 band/.style={fill=mergeblue,fill opacity=.55,draw=none},
 bandedge/.style={draw=edgeblue,line width=.35pt,dash pattern=on 1.5pt off 1pt},
 head/.style={font=\scriptsize\itshape,inner sep=0pt,text=edgeblue},
 small/.style={font=\scriptsize,inner sep=0pt,text=inkblack},
 tag/.style={font=\scriptsize\bfseries,inner sep=0pt,text=inkblack}]
\definecolor{edgeblue}{HTML}{34536D}
\definecolor{mergeblue}{HTML}{B9CDE0}
\definecolor{blockred}{HTML}{A23B2A}
\definecolor{inkblack}{HTML}{1F2A36}
\foreach \dx/\name in {0/a,132/b}{
 \begin{scope}[xshift=\dx]
  \draw[axis,-{Stealth[length=2.6pt,width=2.2pt]}] (0,0) -- (106,0);
  \draw[axis,-{Stealth[length=2.6pt,width=2.2pt]}] (0,0) -- (0,52);
  \node[small,anchor=north] at (103,-2) {$t$};
  \node[small,anchor=south west] at (2,46) {$\langle O\rangle$};
 \end{scope}}
\fill[band] plot[domain=0:5,samples=90] ({20*\x},{40*(f(\x)+0.07*\x)+6}) -- plot[domain=5:0,samples=90] ({20*\x},{40*(f(\x)-0.07*\x)+6}) -- cycle;
\draw[bandedge] plot[domain=0:5,samples=90] ({20*\x},{40*(f(\x)+0.07*\x)+6});
\draw[bandedge] plot[domain=0:5,samples=90] ({20*\x},{40*(f(\x)-0.07*\x)+6});
\draw[exact] plot[domain=0:5,samples=120] ({20*\x},{40*f(\x)+6});
\draw[{Stealth[length=2.2pt,width=2pt]}-{Stealth[length=2.2pt,width=2pt]},draw=inkblack,line width=.4pt] (100,{40*f(5)+6}) -- (100,{40*(f(5)+0.35)+6});
\node[small,anchor=base east] at (98,40.5) {grows with $t$};
\node[tag,anchor=base west] at (0,61) {(a)};
\node[head,anchor=base west] at (11,61) {symbolic bound: \B, \Mo};
\node[small,anchor=base west] at (0,-14) {$\lvert\delta\langle O\rangle\rvert\le2\lVert O\rVert\,r\,C_p\,\Delta t^{p+1}$};
\node[small,anchor=base west] at (0,-23.5) {from commutators of the terms;};
\node[small,anchor=base west] at (0,-33) {any state and observable};
\begin{scope}[xshift=132]
 \draw[exact] plot[domain=0:5,samples=120] ({20*\x},{40*f(\x)+6});
 \foreach \k in {0,...,10}{\fill[blockred] ({10*\k},{40*(f(\k/2)+g(\k/2))+6}) circle[radius=1.15];}
 \draw[draw=inkblack,line width=.4pt] (10,{40*f(0.5)+6}) -- (10,{40*(f(0.5)+g(0.5))+6});
 \draw[draw=inkblack!70,line width=.3pt] (11.5,{40*(f(0.5)+0.5*g(0.5))+6}) -- (24,39);
 \node[small,anchor=west] at (24.5,39) {$E_N(r)$: largest gap};
 \node[tag,anchor=base west] at (0,61) {(b)};
 \node[head,anchor=base west] at (11,61) {concolic estimate: \Mt};
 \node[small,anchor=base west] at (0,-14) {$E_N(r)=\max_k\lvert\delta\langle O\rangle_N(t_k)\rvert$};
 \node[small,anchor=base west] at (0,-23.5) {simulated for the task's state;};
 \node[small,anchor=base west] at (0,-33) {exact to 14 qubits, fitted above};
\end{scope}
\end{tikzpicture}
 \caption{Two estimates of the Trotter error, sketched for one relaxing observable (not to scale; Fig.~\ref{fig:conobs} gives the numbers). (a)~The symbolic bound adds a commutator bound per step, so the band it allows widens with time; it holds for every state and observable. (b)~The concolic estimate simulates the task's own state and takes the largest gap between the circuit's values at the step times (dots) and the exact curve.}
 \label{fig:trotter-estimates}
\end{figure}

\begin{figure}[t]
  \centering \includegraphics[width=\columnwidth]{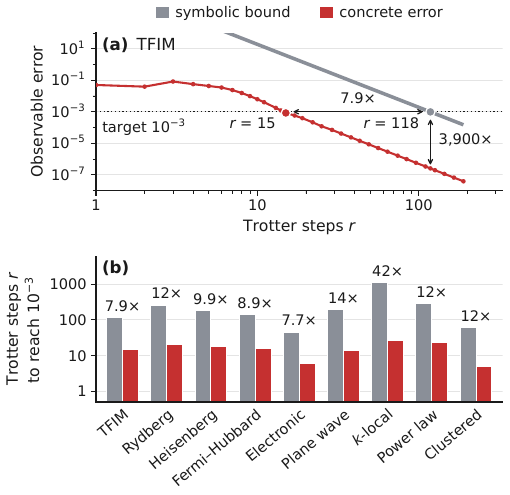}
  \caption{\label{fig:conobs} Symbolic observable error bound is three to four orders of magnitude higher than the concrete error (six for the $k$-local model). (a)~Error against step count for TFIM. (b)~The bound asks for 7.7--13.7$\times$ more Trotter steps than needed for eight of the nine Hamiltonians (12 qubits, $t=5$, $\etrot=10^{-3}$).}
\end{figure}

\begin{figure*}[t]
  \centering \includegraphics[width=\textwidth]{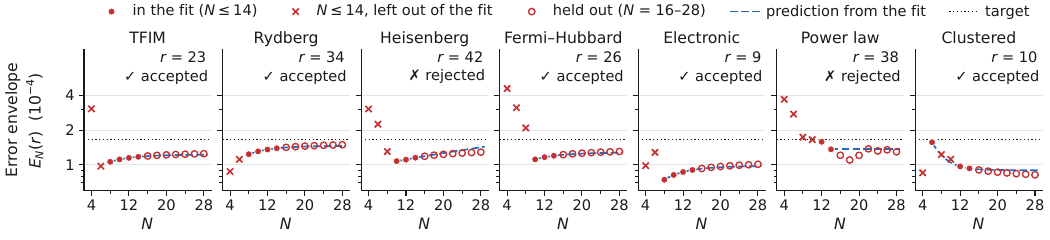}
  \caption{\label{fig:obspre} For some Hamiltonians, observables and inputs, observable error for large systems (e.g. 28 qubits) can be extrapolated from the execution on small systems. The fit extrapolation function is Hamiltonian, observable and input dependent; our compiler uses the exponential fit $E_\infty+Ae^{-N/B}$ of Eq.~\eqref{eq:size-fit} for every Hamiltonian. Fit on $N\le14$ (filled markers), checked on $N=16$--$28$ (open markers); $t=5$. Each panel shows the $r$ predicted for $N=28$ from $N\le14$ and the verdict of the acceptance check at that $r$. The check rejects Heisenberg because the three sizes in its fit do not level off, and the power-law model because the two sizes in its fit differ by $16\%$ (limit $10\%$).}
\end{figure*}

From here on, $\eacc$ is the acceptable error of the estimated expectation value of $O$. A unitary within spectral-norm distance $\eta$ of the ideal one shifts this expectation value by at most $2\lVert O\rVert\eta$, where $\lVert O\rVert$ is the spectral norm of $O$. So does a fault that occurs with probability $\eta$. The errors of the layers add~\cite{watrous2018theory} (Appendix~\ref{app:lemmas}). Eq.~\eqref{eq:error-cost} adds two kinds of error: $\estat$ and $\etrot$ are errors of the expectation value, while $\esyn$ is a unitary error and $\emagic$ a fault probability (the Clifford+$U_3$ layer is exact). At the observable, the budget is therefore
\begin{equation}
 \begin{aligned}
 &\estat+\etrot\\
 &\quad+2\lVert O\rVert\,(\esyn+\emagic)\leq\eacc.
 \end{aligned}
 \label{eq:total-budget}
\end{equation}
The four terms on the left are the \emph{shares} of the sampling, Trotter, synthesis and magic layers. A share is always meant at the observable, so the synthesis share is $2\lVert O\rVert\esyn$. By Hoeffding's inequality, the average of
\begin{equation}
 N_{\mathrm{shots}}\geq\left\lceil\frac{2\lVert O\rVert^{2}}{\estat^{2}}\ln\frac{2}{\delta_{\mathrm{c}}}\right\rceil
 \label{eq:shot-count}
\end{equation}
shots lies within $\estat$ of the expectation value with confidence $1-\delta_{\mathrm{c}}$. The shot count depends only on $\estat$: moving budget to $\estat$ cuts shots but leaves less for the circuit.

\emph{Symbolic Trotter bound.} Childs et al.~\cite{childs2019trotter} bound the unitary error of one step $S_p(\Delta t)$ of a $p$th-order formula, with $\Delta t=t/r$, by $C_p\Delta t^{p+1}$. Here $C_p$ is the explicit constant of the commutator bound~\cite[Thm.~10]{childs2019trotter}: a weighted sum of the norms of nested commutators $[H_{\gamma_{p+1}},\cdots[H_{\gamma_2},H_{\gamma_1}]\cdots]$ of $p+1$ terms, in which each term is commuted only with the terms applied after it in the step. It is zero when all terms commute and scales as the sum of these norms over all $\gamma_1,\dots,\gamma_{p+1}$~\cite[Thm.~11]{childs2019trotter}. The errors of the $r$ steps add, so the observable error is at most $2\lVert O\rVert\,r\,C_p\,\Delta t^{p+1}$ (Fig.~\ref{fig:trotter-estimates}(a)). \B and \Mo take the smallest step count that meets the Trotter share,
\begin{equation}
 r=\left\lceil\left(\frac{2\lVert O\rVert\,C_p\,t^{p+1}}{\etrot}\right)^{1/p}\right\rceil.
 \label{eq:step-count}
\end{equation}
The bound holds for every state and every observable, so it is loose for the task's own state and observable.

\emph{Concolic Trotter estimate.} \Mt instead simulates the compiled step on the task's initial state and takes the largest error of the expectation value of $O$ at the step times, the error envelope $E_N(r)$ (Fig.~\ref{fig:trotter-estimates}(b), Section~\ref{sec:state-dependent}). Up to 14 qubits this is the concrete error, so the estimate is tight. Above 14 qubits, it is predicted from smaller systems: an estimate, not an upper bound.

Fig.~\ref{fig:conobs} compares the two at 12 qubits for the Hamiltonians of Table~\ref{tab:benchmarks}, with the whole budget on the Trotter error and the term order that \Mo selects. At the step count it asks for, the bound is $3.9{\times}10^{3}$ to $4.0{\times}10^{4}$ times the concrete error ($3.6{\times}10^{6}$ times for the $k$-local model). The step count of a fourth-order product formula scales as the error to the power $-1/4$, so for eight Hamiltonians the bound asks for $7.7\times$ to $13.7\times$ more Trotter steps than needed, and for the $k$-local model $42\times$ more.

\subsection{Initial-State- and Observable-Dependent Trotter Error}
\label{sec:state-dependent}
Fig.~\ref{fig:conobs} shows that for a given initial state and observable, the required Trotter step count can be much smaller than the worst-case bound suggests: the bound asks for up to $42\times$ more Trotter steps. Simulations at classically accessible sizes have been used to choose Trotter steps for larger quench simulations~\cite{flannigan2022propagation,alam2025fermionic}, and local-observable Trotter errors have been observed to change little with system size~\cite{heyl2019quantum,bark2026constant}. These studies report this behavior for specific models. \Mt turns it into a procedure that predicts the error from short chains and detects when its prediction fails.

\paragraph{Observable error}
Consider an open chain of $N$ qubits, an initial state $\psi_N$, and an observable $O$. For a product-formula step $S_p=S_p(\Delta t)$ with $\Delta t=t/r$, the observable-level Trotter error at $t_k=k\Delta t$ is
\begin{equation}
 \begin{aligned}
 \delta\langle O\rangle_N(t_k)
 &=\langle\psi_N|S_p^{\dagger k}\,O\,S_p^{k}|\psi_N\rangle\\
 &\quad-\langle\psi_N|e^{iH_Nt_k}Oe^{-iH_Nt_k}|\psi_N\rangle.
 \end{aligned}
 \label{eq:task-error}
\end{equation}
We use the largest absolute error over the step times, $E_N(r)=E_N(t;t/r)=\max_{0\leq k\leq r}\lvert\delta\langle O\rangle_N(t_k)\rvert$, which we call the error envelope. It also covers a readout at an earlier time. The required step count is
\begin{equation}
 r_{\mathrm{need}}(N)=\min\{r:E_N(r)\leq\zeta\,\etrot\},
 \label{eq:r-need}\csname ltx@label\endcsname{eq:envelope-target}%
\end{equation}
where $\etrot$ is the Trotter share in Eq.~\eqref{eq:total-budget} and $\zeta=0.9$ is a safety factor.

\paragraph{Extrapolating error from small systems}
An observable acting on a few sites is affected by distant sites only once their influence has had time to reach it, and so is its Trotter error. Consider chains built from the same finite-range interactions, with initial states whose reduced density matrices agree closely on the sites near $O$, and the same product formula at each length. Both the exact evolution and the circuit obey a Lieb--Robinson bound~\cite{lieb1972finite,nachtergaele2006lieb,nachtergaele2019quasi}. For two chains of $N<M$ qubits, with the shorter chain contained in the longer one, one can show (Appendix~\ref{app:size-convergence}, stated there for $\lVert O\rVert\leq1$) that
\begin{equation}
 \begin{gathered}
 \lvert E_N(t;\Delta t)-E_M(t;\Delta t)\rvert\leq b_N(t),\\
 b_N(t)=4c\lVert O\rVert\,e^{-\mu(R-a-\kappa vt)}+\delta_P\,\varepsilon_P(t),
 \end{gathered}
 \label{eq:size-convergence}
\end{equation}
where $R$ is the distance from $O$ to the nearer end of the shorter chain, $a$ is the interaction range, $\kappa=\sum_i\lvert f_i\rvert$ is the sum of the absolute time coefficients in one Trotter step, and $c,v,\mu$ are independent of chain length and step size. The second term covers initial states that differ near $O$: $\delta_P$ bounds the trace norm of the difference between the two initial states on the sites $P$ within distance $R$ of $O$, and $\varepsilon_P(t)$ is the Trotter error of $O$ restricted to $P$. Product states whose site factors are fixed to the lattice give $\delta_P=0$, as in the seven workloads of Table~\ref{tab:benchmarks} that have a family of smaller sizes (all but the plane-wave and $k$-local models). {\it At fixed $t$, the first term decreases exponentially as $O$ is moved farther from the chain ends, for every step size.} A similar light-cone argument shows that the error of a local observable in an analog simulator, whose Hamiltonian deviates from the target by small local perturbations, does not depend on the system size~\cite{trivedi2024quantum,cai2024stochastic}. However, this convergence can require chains too large to simulate classically. The observables of Table~\ref{tab:benchmarks} average such local terms over all sites. The bound applies to each term; the terms near the two ends, a fraction of order $1/N$, do not converge, which adds a correction of order $1/N$ to $E_N$ (used as a cross-check in Section~\ref{sec:eval-end-to-end}). The Rydberg and power-law models have terms on all pairs, outside the finite-range assumption, and the on-site energies of the electronic-structure chain change with $N$; for these models only the acceptance check below justifies a prediction.

\paragraph{Early error maximum}
In practice the above error converges at small $N$. For small steps, a $p$th-order formula at the step times equals exact evolution under $H+V$, with $V=\mathcal{O}(\Delta t^p)$, which changes the weights and frequencies of the oscillations of $\langle O\rangle$~\cite{chen2025commutant,chertkov2026robustness}. As the observable relaxes, oscillations at different frequencies fall out of step and partly cancel~\cite{heyl2019quantum,chertkov2026robustness}, and the largest error often occurs early, at a time $s_N^*$ much smaller than $t$. Applying Eq.~\eqref{eq:size-convergence} up to $s_N^*$ puts $\kappa vs_N^*$ in place of $\kappa vt$: fewer sites can influence $O$ by then, so the Trotter error converges with system size at smaller $N$. Relaxation alone does not guarantee an early maximum, so the envelope always covers the full window $[0,t]$.

\paragraph{Predicting Trotter error}
Up to 14 qubits, a limit we set for compile time, the compiler computes $E_N(r)$ exactly at the task's size. Above 14 qubits it simulates the same Hamiltonian family at $N=4,6,\dots,14$. It leaves out sizes with a late error peak that $N=14$ does not share, a finite-size effect. Each smaller size uses the term order built by the ordering rule that was selected at the task's size. In our numerical study (Table~\ref{tab:benchmarks}), we focus on product initial states. As Eq.~\eqref{eq:size-convergence} suggests, for each candidate $r$ we fit
\begin{equation}
 E_N(r)\approx E_\infty+Ae^{-N/B}
 \label{eq:size-fit}
\end{equation}
to its four largest remaining sizes, or to three if only three remain. The fit predicts $E_N(r)$ at the task's size. The \emph{acceptance check} passes if the limit $E_\infty$ lies within $10\%$ of $E_{14}(r)$ and, with four sizes, a refit without the smallest moves $E_\infty$ by at most $10\%$. With two sizes, $E_{14}(r)$ is the prediction, and the two must agree within $10\%$; with one size the check fails. The compiler makes the check twice, at the first of $r=8,16,32,\dots$ whose $E_{14}(r)$ meets the target $\zeta\,\etrot$ and at the step count it selects, and falls back to the symbolic bound if either fails. We call the resulting $E_N(r)$ the \emph{concolic estimate} of the observable-level Trotter error. Above 14 qubits it is an estimate, not a bound.

Fig.~\ref{fig:obspre} tests the fit on the seven Hamiltonians that have a family of smaller sizes, with a fourth-order formula over groups of commuting terms, step counts $r$ spaced by three and, as reference, the same formula with $4r$ steps, whose own error is about $1/256$ of that of the $r$-step formula. State-vector simulation, which builds no unitary, gives the ground-truth error for every size up to $N=28$; the 14-qubit limit above is the one we set for compile time. The error target, $1.67{\times}10^{-4}$, compared with $E_N(r)$ without the factor $\zeta$, lies between the Trotter share of the equal split and those of \sMt in Section~\ref{sec:evaluation}. On this grid, at the step count predicted for $N=28$, the acceptance check accepts five Hamiltonians and rejects Heisenberg and the power-law model. For the five, the step count predicted from $N\leq14$ for each size from $N=16$ to $28$ equals the count needed at that size. Accepted predictions lie between $4\%$ below and $10\%$ above the concrete error; in the compiler's fourth-order runs, which fit the sizes up to 12, the concrete error is $0.5\%$ to $8.6\%$ above the prediction (Section~\ref{sec:eval-end-to-end}). The first of the compiler's two checks also rejects the electronic and the clustered model, which leaves the three Hamiltonians that the fourth-order runs of Section~\ref{sec:eval-end-to-end} accept; with the second-order formula of the 100-qubit runs the clustered model passes both checks.

\subsection{\texorpdfstring{Estimating Synthesis and Magic Error}{Estimating Synthesis and Magic Error}}
\label{sec:concolic-unitary}

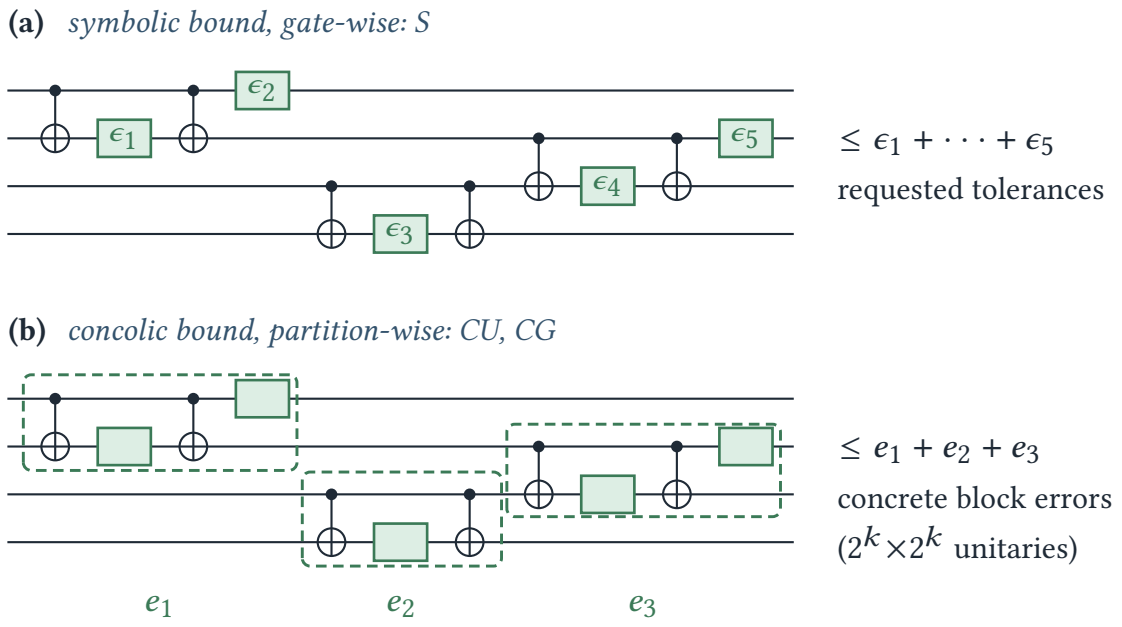
\begin{figure}[t]
 \centering \begin{tikzpicture}[x=1pt,y=1pt,
 wire/.style={draw=inkblack,line width=.4pt},
 rot/.style={draw=synthgreen,fill=synthfill,line width=.5pt,minimum width=10pt,minimum height=7pt,inner sep=0pt,font=\tiny,text=synthgreen},
 cnot/.style={draw=inkblack,line width=.4pt},
 block/.style={draw=synthgreen,line width=.55pt,dash pattern=on 2pt off 1.2pt,rounded corners=1.5pt},
 head/.style={font=\scriptsize\itshape,inner sep=0pt,text=edgeblue},
 small/.style={font=\scriptsize,inner sep=0pt,text=inkblack},
 tol/.style={font=\scriptsize,inner sep=0pt,text=synthgreen},
 tag/.style={font=\scriptsize\bfseries,inner sep=0pt,text=inkblack}]
\definecolor{edgeblue}{HTML}{34536D}
\definecolor{synthgreen}{HTML}{3B7A57}
\definecolor{synthfill}{HTML}{DDEEE4}
\definecolor{inkblack}{HTML}{1F2A36}
\def\stepcircuit{%
 \foreach \y in {0,9,18,27}{\draw[wire] (0,\y) -- (148,\y);}
 \foreach \x/\c/\t in {9/27/18,35/27/18,61/9/0,87/9/0,100/18/9,126/18/9}{%
  \draw[cnot,fill=white] (\x,\t) circle[radius=2.6];
  \draw[cnot] (\x,\c) -- (\x,\t-2.6);
  \draw[cnot] (\x-2.6,\t) -- (\x+2.6,\t);
  \fill[inkblack] (\x,\c) circle[radius=1.1];}}
\begin{scope}
 \node[tag,anchor=base west] at (0,38) {(a)};
 \node[head,anchor=base west] at (11,38) {symbolic bound, gate-wise: \B};
 \stepcircuit
 \foreach \x/\y/\i in {22/18/1,48/27/2,74/0/3,113/9/4,139/18/5}{\node[rot] at (\x,\y) {$\epsilon_{\i}$};}
 \node[small,anchor=base west] at (156,16) {$\le\epsilon_1+\dots+\epsilon_5$};
 \node[small,anchor=base west] at (156,6.5) {requested tolerances};
\end{scope}
\begin{scope}[yshift=-58]
 \node[tag,anchor=base west] at (0,38) {(b)};
 \node[head,anchor=base west] at (11,38) {concolic bound, partition-wise: \Mo, \Mt};
 \stepcircuit
 \foreach \x/\y in {22/18,48/27,74/0,113/9,139/18}{\node[rot] at (\x,\y) {};}
 \draw[block] (3,13.5) rectangle (54.5,31.5);
 \draw[block] (55.5,-4.5) rectangle (93,13.2);
 \draw[block] (94,4.8) rectangle (145.5,22.2);
 \foreach \x/\j in {28.75/1,74.25/2,119.75/3}{\node[tol,anchor=base] at (\x,-13) {$e_{\j}$};}
 \node[small,anchor=base west] at (156,16) {$\le e_1+e_2+e_3$};
 \node[small,anchor=base west] at (156,6.5) {concrete block errors};
 \node[small,anchor=base west] at (156,-3) {($2^k{\times}2^k$ unitaries)};
\end{scope}
\end{tikzpicture}
 \caption{Two bounds on the synthesis error of one Trotter step. Green boxes are rotations, each synthesized into Clifford+$T$ gates. (a)~Gate-wise: the step is charged the sum of the tolerances requested for its rotations. (b)~Partition-wise: the step is cut into blocks of at most $k$ qubits ($k=8$ in experiments; two in the sketch), and each block is charged its concrete error, computed from its synthesized and ideal unitaries.}
 \label{fig:synthesis-estimates}
\end{figure}

One Trotter step is a Clifford+$U_3$ circuit. Synthesis turns each of its rotations into Clifford+$T$ gates within a requested tolerance. The result is a fixed unitary close to the ideal one, so the synthesis error is coherent, and the errors of the $r$ steps add.

\emph{Symbolic synthesis bound.} \B synthesizes each rotation alone and charges a step the sum of the tolerances $\epsilon_i$ requested for its rotations (Fig.~\ref{fig:synthesis-estimates}(a)). The synthesis share is met when $r\sum_i\epsilon_i\leq\esyn$.

\emph{Concolic synthesis bound.} Here the second observation applies. \Mo and \Mt cut the step into blocks of at most $k=8$ qubits. Once the rotations of a block are synthesized, the error $e_j$ of the whole block against its ideal unitary is computed from the two $2^k\times2^k$ matrices (Fig.~\ref{fig:synthesis-estimates}(b)). Errors of blocks add~\cite{watrous2018theory}, so the synthesis share is met when
\begin{equation}
 r\sum_{j}e_j\leq\esyn.
 \label{eq:block-sum}
\end{equation}
{The left side is a \emph{concolic} bound}: concrete errors of pieces, combined by a symbolic rule. It is still a proven bound. For the same gates it is $1.6\times$ to $2.7\times$ lower than the symbolic bound (Section~\ref{sec:evaluation}), because a synthesized gate is usually more accurate than requested, and the errors of neighboring gates rarely line up in the worst way (Fig.~\ref{fig:triangle-inequality}).

\emph{Magic error.} The Clifford+$T$ circuit runs on a surface code, where faults are random events rather than a fixed deviation. Each of the $N_T$ $T$ gates consumes a magic state that is faulty with probability $p_{T,i}$, set by the factory that distilled it. Each of the $N_{\mathrm{LS}}$ lattice-surgery steps fails with probability at most $p_{\mathrm{LS}}$, set by the code distance. A union bound gives
\begin{equation}
 \sum_{i=1}^{N_T}p_{T,i}+N_{\mathrm{LS}}\,p_{\mathrm{LS}}\leq\emagic.
 \label{eq:logical-sum}
\end{equation}
This symbolic bound is tight to first order in the fault probabilities, so all three workflows use it. In the magic layer the gain comes from allocation instead: a $T$ gate may use a cheaper, noisier magic state as long as the sum fits (Section~\ref{sec:impl}).

\section{Implementation}
\label{sec:impl}

We implement the mechanisms described using the BQSKit~\cite{bqskit} compiler and provide three compilation workflows: a) the baseline \B{}, which allocates the error budget of Eq.~\eqref{eq:total-budget} statically across stages and uses symbolic bounds; b) \Mo{}, and c) \Mt{}. Each workflow can also split the budget with the global budget search described at the end of this section (\sB, \sMo, \sMt).

\begin{figure}[t]
 \centering
 \includegraphics[width=\columnwidth]{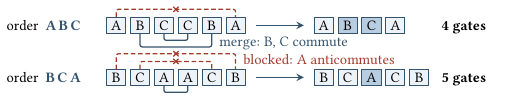}
 \caption{Term order sets which Pauli evolution gates merge.}
 \label{fig:commuting-merge}
\end{figure}

\begin{figure}[t]
 \centering
 \includegraphics[width=\columnwidth]{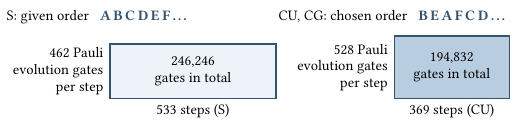}
 \caption{Term order of \Mo and \Mt: the fewest gates in total (the area) under the symbolic bound; Rydberg, 12 qubits.}
 \label{fig:reordering}
\end{figure}

\paragraph{Pauli-term reordering under the symbolic Trotter bound} A step is a sequence of \emph{Pauli evolution gates} $e^{-i\theta P}$ in which the terms run forward and then backward (five times in a fourth-order step). The term order changes the constant $C_p$ of Eq.~\eqref{eq:step-count}, and also the number of gates per step: two occurrences of a term merge into one gate when every gate between them commutes with it (Fig.~\ref{fig:commuting-merge}). \B keeps the given order. \Mo and \Mt build up to 20 candidate orders (the given one, structured ones: reversed, sorted by coefficient or Pauli weight, grouped by commutation; and seeded random ones), discard those that need more steps than the given order, and keep the one with the fewest Pauli evolution gates in total (Fig.~\ref{fig:reordering}).

\paragraph{Step count from the concolic estimate} Up to 14 qubits, for the task's initial state $\psi_N$ and observable $O$, \Mt applies the compiled step $r$ times to $\psi_N$ at the size $N$ that is compiled, records $\langle O\rangle$ after every step, and compares with the exact evolution at the same times $t_k=k\,t/r$, computed by exact diagonalization of $H$. The largest deviation over $k=0,\ldots,r$ is the error envelope $E_N(t;t/r)$ of Section~\ref{sec:state-dependent}, the largest absolute value of Eq.~\eqref{eq:task-error} over the step times: a floating-point computation for one state and one observable, not a bound. Above 14 qubits, the envelope is predicted from smaller sizes, and the acceptance check of Section~\ref{sec:state-dependent} decides between the prediction and the fallback to the symbolic bound. The target is Eq.~\eqref{eq:envelope-target}, $E_N(t;t/r)\leq\zeta\,\etrot$ with a safety factor $\zeta=0.9$.

An $r$ that meets the target while $r-1$ does not is found by a scan that starts at $r=8$: it halves $r$ while the target is met, or doubles $r$ until it is, which brackets the crossing between $r/2$ and $r$; a log-log interpolation of the envelope inside the bracket chooses where the unit steps start, and these move down while $E_N(t;t/(r-1))$ still meets the target or up until $E_N(t;t/r)$ does, ending at the $r$ with $E_N(t;t/r)\leq\zeta\,\etrot<E_N(t;t/(r-1))$. Both $r$ and $r-1$ are therefore simulated, the procedure is deterministic, and it is followed literally where the envelope is not monotone in $r$. The result is $r_{\mathrm{need}}$ of Eq.~\eqref{eq:r-need} when the envelope decreases with $r$.

\paragraph{Pauli-Term fusion for downstream FT synthesis}
Recent work~\cite{morisaki,weidenCyclosynth} introduces novel direct $U_3$ synthesis which augments the ubiquitous {\tt gridsynth}~\cite{ross2014synthesis,kliuchnikov2016practical} optimal $R_Z$ synthesis, and can decrease $T$ count by $\approx 3\times$. To leverage these advances in FT synthesis, we adapt Non-Clifford Fusion~\cite{li2025fusion} to combine several rotations into one $U_3$. Two Pauli strings either commute or anticommute. For two neighboring   rotations about anticommuting strings, one Clifford $C$ maps the strings onto the $Z$ and $X$ axes of a single qubit, where their product is just one general one-qubit gate $U_3$; the pair becomes $C$, one $U_3$, $C^\dagger$. A third string equal to their product, up to phase, maps to $Y$ and joins, as do repeats of any of the three, so a run of two or more $R_Z$ rotations becomes one $U_3$ gate~\cite{li2025fusion}. Commuting neighbors cannot be fused this way, because they are not confined to one qubit. In Fig.~\ref{fig:compilation-workflow}, the seven rotations of box~2 become four one-qubit gates in box~3: three fused pairs and one rotation left alone.

We take the fusion rule and the Clifford construction from Non-Clifford Fusion~\cite{li2025fusion} but not its grouping, which reorders non-adjacent strings and thereby changes the product formula and its Trotter error. We keep the Pauli-term order of the Trotter stage, fuse only contiguous runs (a dynamic program picks the non-commuting terms into the fewest groups), and leave the rest as $R_Z$ rotations. \B{}, \Mo and \Mt all run this pass: the symbolic Trotter bound is computed before fusion and stays valid because fusion preserves the order and is exact, and \Mo and \Mt inherit the same pass unchanged. 

\paragraph{Symbolic unitary synthesis error budgeting}
This rule allocates to each of the $r$ identical steps the budget
    $\epsilon_{\mathrm{step}}=\esyn/r$
    (Section~\ref{sec:concolic-unitary}). \B spreads it evenly over the
    $N_{\mathrm{targets}}$ rotations of the step, requesting
    the tolerance $\epsilon_{\mathrm{step}}/N_{\mathrm{targets}}$ from
    every one of them, and bounds the step by the sum of the
    requests; it computes no concrete error (Fig.~\ref{fig:synthesis-estimates}(a)).

\paragraph{Concolic unitary synthesis error budgeting} \Mo and \Mt charge each block its concrete error. BQSKit~\cite{bqskit} partitions the Clifford+$U_3$ circuit into blocks $B_1,\ldots,B_m$ of at most $k$ qubits ($k=8$), small enough that each block's error can be computed numerically. Each block gets its own tolerance $\epsilon_{B_j}$, shared by its rotations, so that its concrete error $e_j$ and its $T$ count $T_j$ depend only on $\epsilon_{B_j}$, and the budget constrains the concrete errors:
\begin{equation}
 \min_{\epsilon_{B_1},\ldots,\epsilon_{B_m}}\ \sum_{j=1}^{m}T_j
 \quad\text{s.t.}\quad \sum_{j=1}^{m}e_j\leq\epsilon_{\mathrm{step}}.
 \label{eq:allocation-problem}
\end{equation}

An evolutionary search improves a set of 32 trial allocations, the \emph{candidates}. A candidate gives every block a tolerance \emph{level} (four per decade); the first ones are the uniform allocation of \B and one-level variations of it. In each round, every candidate is adjusted greedily: blocks are tightened until $\sum_je_j\leq\epsilon_{\mathrm{step}}$, then loosened while this holds, most $T$ gates saved per unit of added error first. Greedy steps can miss cheaper allocations, so the round keeps the cheapest candidate and replaces each other one by a mix of two parents, each the cheaper of two random candidates: every block takes its level from either parent, and some levels change by one. The seeded search stops after ten rounds without improvement or 50 in all, and returns the cheapest candidate, or the uniform allocation with its symbolic bound if none meets the budget with as few $T$ gates.

\begin{figure}[t]
 \centering
 \includegraphics[width=\columnwidth]{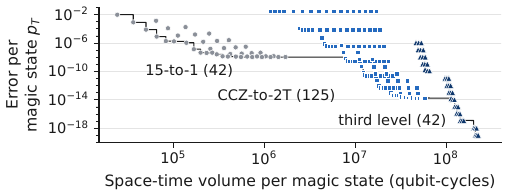}
 \caption{Factory classes at physical error rate $10^{-3}$. The line joins those that no other class beats in both volume and error.}
 \label{fig:factory-catalog}
\end{figure}

\paragraph{Magic-state budgeting} Recent work~\cite{puremagic} indicates that $T$ count or depth are not necessarily good proxies for the execution time overhead of a circuit. In this paper we use resource estimation to calculate the space-time volume of the compiled circuits for the surface code with lattice surgery~\cite{litinski2018surface,harrigan2024qualtran}. A factory class is one factory configuration, with an error per magic state $p_T$ and a space-time volume per state (Fig.~\ref{fig:factory-catalog}). There are three types: 42 single-level 15-to-1 factories~\cite{litinski2019distillation} and 125 two-level CCZ-to-2T factories~\cite{gidney2019efficientmagicstate}, both from Qualtran~\cite{harrigan2024qualtran}, and 42 classes with a third 15-to-1 level, our analytic model, used only when the others cannot satisfy Eq.~\eqref{eq:logical-sum}. \B serves every $T$ gate from one factory class at one code distance, the cheapest pair that satisfies Eq.~\eqref{eq:logical-sum}. \Mo and \Mt also choose how many magic states each factory class supplies: a branch-and-bound search with a work limit looks for the mix, of any number of classes, with the smallest volume under the same constraint. Single-class plans are among its candidates, so the mix never costs more than the plan of \B on the same circuit.

\paragraph{Global budget search}\label{sec:split}\label{sec:global}
The equal split gives each layer a quarter of the acceptable error, $\estat=\etrot=2\lVert O\rVert\esyn=2\lVert O\rVert\emagic=\eacc/4$. The global budget search varies the four shares to minimize the cost of Eq.~\eqref{eq:physical-cost}. A fast cost model scores 216 splits on a grid (six sampling shares from 20\% to 80\% of $\eacc$, each with the 36 ways to divide the rest among the other three layers in tenths) and refines the three cheapest: for each split it recomputes the step count, the factory plan and the shots, and interpolates the $T$ count between four syntheses of one step. In at most two rounds, a split that promises more than $1\%$ gain is evaluated with a real synthesis. The cheapest evaluated split, the equal split included, is then compiled in full, and that compilation is what we report.

\section{Evaluation}
\label{sec:evaluation}
\label{sec:eval-setup}\label{sec:benchmarks}

\begin{figure*}[t]
 \centering
 \includegraphics[width=\textwidth]{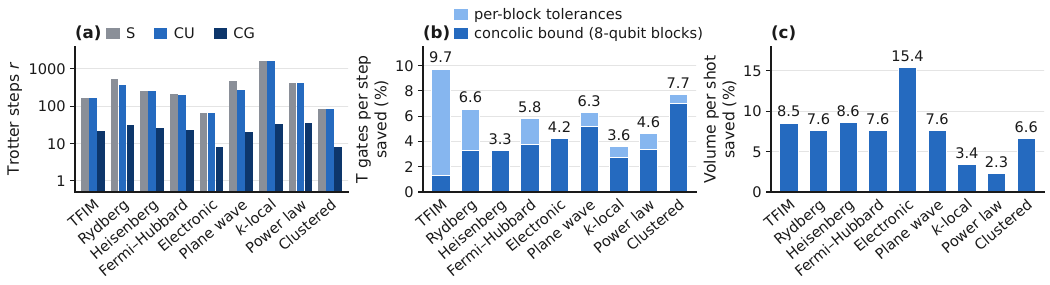}
 \caption{One layer at a time, $N=12$. (a)~Trotter steps of \B, \Mo and \Mt. (b)~$T$ gates per Trotter step saved (\%) against the uniform tolerance of \B, stacked: by the concolic bound from 8-qubit blocks, then by per-block tolerances. (c)~Space-time volume per shot saved (\%) by a mix of factory classes against one class. Panels (b) and (c) use the circuit compiled by \Mt.}
 \label{fig:per-stage}
\end{figure*}

\begin{table}[t]
 \centering
 \caption{The nine types of Hamiltonians and their tasks}
 \label{tab:benchmarks}
 \footnotesize
 \setlength{\tabcolsep}{2.5pt}
 \begin{tabular}{@{}l>{\raggedright\arraybackslash}p{4.4cm}ll@{}}
  \toprule
  Name & Model & Initial state & $O$\\
  \midrule
  TFIM & transverse-field Ising chain, $J=h=1$~\cite{pfeuty1970ising} & $|00\cdots\rangle$ & $M_Z$\\\addlinespace[1.5pt]
  Rydberg & Rydberg atoms, van der Waals tails on all pairs; $\Omega=1$, $\Delta=0.1$, $R_b=1.5$~\cite{bernien2017rydberg} & $|0101\cdots\rangle$ & $n^{\mathrm{s}}$\\\addlinespace[1.5pt]
  Heisenberg & isotropic Heisenberg chain, $J=1$~\cite{bethe1931heisenberg} & $|0101\cdots\rangle$ & $M_Z^{\mathrm{s}}$\\\addlinespace[1.5pt]
  Fermi--Hubbard & spinful chain of $N/2$ sites, hopping~1, on-site repulsion 4~\cite{hubbard1963electrons} & $|1100\cdots\rangle$ & $n^{\mathrm{s}}_{\mathrm{site}}$\\\addlinespace[1.5pt]
  Electronic & spinless fermions: hopping 0.8, neighbor repulsion 0.5, on-site gradient 0.2~\cite{whitfield2011electronic} & $|1010\cdots\rangle$ & $n^{\mathrm{s}}$\\\addlinespace[1.5pt]
  Plane wave & jellium in the plane-wave dual basis, all-to-all~\cite{babbush2018plane} & $|1^{N/2}0^{N/2}\rangle$ & $n^{\mathrm{h}}$\\\addlinespace[1.5pt]
  $k$-local & $k=2$: $XX$, $YY$, $ZZ$ on all pairs, random coefficients in $[-1,1]$~\cite{childs2019trotter} & $|00\cdots\rangle$ & $M_Z$\\\addlinespace[1.5pt]
  Power law & Heisenberg coupling $|i-j|^{-4}$ on all pairs, random $Z$ fields in $[-1,1]$~\cite{childs2019trotter} & $|0101\cdots\rangle$ & $M_Z^{\mathrm{s}}$\\\addlinespace[1.5pt]
  Clustered & the Heisenberg chain at $J=1/3$, terms ordered by two-site clusters~\cite{peng2020simulating} & $|0101\cdots\rangle$ & $M_Z^{\mathrm{s}}$\\
  \bottomrule
 \end{tabular}\\[3pt]
 \parbox{\columnwidth}{\footnotesize\raggedright\lineskiplimit=1pt\lineskip=1pt Observables: $M_Z=\sum_jZ_j/N$, $M_Z^{\mathrm{s}}=\sum_j(-1)^jZ_j/N$, $n^{\mathrm{s}}=\sum_j(-1)^jn_j/N$, $n^{\mathrm{s}}_{\mathrm{site}}=\sum_j(-1)^{\lfloor j/2\rfloor}n_j/N$ and $n^{\mathrm{h}}=\sum_js_jn_j/N$, with $n_j=(I-Z_j)/2$, $s_j=1$ for $j<N/2$ and $s_j=-1$ otherwise. The plane wave conserves the particle number, so its density $\sum_jn_j/N$ stays constant; $n^{\mathrm{h}}$ instead measures the imbalance between the initially filled and empty orbitals. For $N=8$, 12, 16, 20 and 100, $\lVert O\rVert=1/2$ for $n^{\mathrm{s}}$, $n^{\mathrm{s}}_{\mathrm{site}}$ and $n^{\mathrm{h}}$, and 1 otherwise. Chains are open. Fermionic models use the Jordan--Wigner mapping.}
\end{table}

\paragraph{Benchmarks}
We compile nine types of Hamiltonians (Table~\ref{tab:benchmarks}), from nearest-neighbor chains to all-to-all interactions. Appendix~\ref{app:hamiltonians} gives their Pauli expansions. Each task starts from a product state and measures an observable $O$ that is averaged over the qubits. Geometric means and ranges are over the nine Hamiltonians.

\paragraph{Settings} We evaluate three compilation workflows: \B~implements the state-of-the-art approach which allocates the error budget statically across compilation layers; \Mo~implements generic symbolic Trotter error bounds and concolic unitary synthesis error bounds; \Mt~implements concolic Trotter error estimates and concolic unitary error synthesis bounds. All three receive the same observable-level budget (Eq.~\eqref{eq:total-budget}) and split it equally among its four shares; the prefix ``searched-'' marks a workflow that instead splits it with the global budget search of Section~\ref{sec:global}. Unless stated otherwise, we use $N=12$ qubits, a fourth-order product formula, simulated time $t=5$, acceptable error $\eacc=10^{-3}$ and confidence parameter $\delta_{\mathrm{c}}=0.05$. For the time being, large programs cannot be executed on quantum computers; verifying their results requires classical simulation of quantum programs. We have chosen $N=12$ as it illustrates the benefits of concolic error estimation, while still being verifiable without large simulation overhead. To show scaling, Section~\ref{sec:eval-end-to-end} repeats the comparison at $N=8$, 16 and 20 and, with a second-order formula, at $N=100$ (Fig.~\ref{fig:n100}), with $N=20$ as its simulation check.

\Mt uses the safety factor $\zeta=0.9$, and \Mo and \Mt use blocks of at most 8 qubits, formed by the BQSKit partitioner~\cite{bqskit}. $R_Z$ rotations are synthesized with {\tt gridsynth}~\cite{ross2014synthesis} to tolerances down to $10^{-15}$ and $U_3$ gates with {\tt cyclosynth}~\cite{weidenCyclosynth} down to $10^{-10}$; a $U_3$ gate that needs a tighter tolerance is synthesized as three $R_Z$ rotations.
The magic layer assumes a surface code with physical error rate $10^{-3}$. For resource estimation we use Qualtran~\cite{harrigan2024qualtran}, searching the 209 factory classes of Fig.~\ref{fig:factory-catalog} (the third level is needed only at $N=100$) and the odd code distances 5 to 45. We report the total execution cost $\mathcal{C}$ of Eq.~\eqref{eq:physical-cost}: space-time volume per shot (physical qubits $\times$ code cycles) times the number of shots. Every reported cost comes from a full compilation.

\subsection{Symbolic Bounds and Concolic Estimates}
\label{sec:eval-bound}

Fig.~\ref{fig:per-stage} shows the results layer by layer.

\paragraph{Trotter layer}
\B takes its step count from the symbolic bound (Eq.~\eqref{eq:step-count}), and so does \Mo, on a searched term order. \Mt takes it from the concolic estimate (Eq.~\eqref{eq:r-need}), which is exact at 12 qubits. \B needs 65 to 1,644 Trotter steps, \Mo 65 to 1,595 and \Mt 8 to 35 (Fig.~\ref{fig:per-stage}(a)). For \Mt that is $7.6\times$ to $48\times$ fewer than \B, $13.4\times$ in geometric mean. The symbolic bound is three to four orders of magnitude above the concrete error, and six for the $k$-local model, which gains most (Fig.~\ref{fig:conobs}). At fourth order, the step count scales as the fourth root of that factor.

\paragraph{Synthesis layer}
\B gives every rotation the same tolerance and bounds a Trotter step by the sum of the tolerances. For the same synthesized gates, the concolic bound from 8-qubit blocks (Eq.~\eqref{eq:block-sum}) is $1.6\times$ to $2.7\times$ lower. The uniform tolerance can therefore be loosened until the concolic bound fills the synthesis share. This saves 1.3\% to 7.0\% of the $T$ gates (Fig.~\ref{fig:per-stage}(b)). The saving is limited  because the $T$ count of a rotation grows only with the logarithm of its tolerance. Results are somewhat independent from partition size: blocks of 6 or 10 qubits save the same or up to 2.2 percentage points less. 

\subsection{Uneven Budgets inside a Layer}
\label{sec:eval-hetero}

Each compilation layer can also split its share unevenly among its pieces.

\paragraph{Synthesis layer}
\Mo and \Mt give each block its own tolerance (Eq.~\eqref{eq:allocation-problem}). Together, the tighter bound and the per-block tolerances save 3.3\% to 9.7\% of the $T$ gates that the rule of \B needs on the same Trotter step ($1.06\times$ fewer in geometric mean).

\paragraph{Magic layer}
\B serves all $T$ gates from one factory class at one code distance. Classes and distances are discrete, so the cheapest feasible choice leaves part of the magic share unused. \Mo and \Mt mix factory classes under the same bound, Eq.~\eqref{eq:logical-sum}. We compare the two rules on the same circuit, the one that \Mt compiles: there the single class uses 24\% to 97\% of the magic share and the mix 83\% to 100\%, which lowers the space-time volume per shot by 2.3\% to 15.4\% (Fig.~\ref{fig:per-stage}(c); $1.08\times$ in geometric mean).

In these two layers the cost grows only with the logarithm of the error, so a better use of the share buys a few percent. In the Trotter layer the cost is a power law of the error, and the gain is an order of magnitude.

\subsection{Error Budget Allocation: End to End}
\label{sec:eval-end-to-end}

\begin{figure}[t]
 \centering
 \includegraphics[width=\columnwidth]{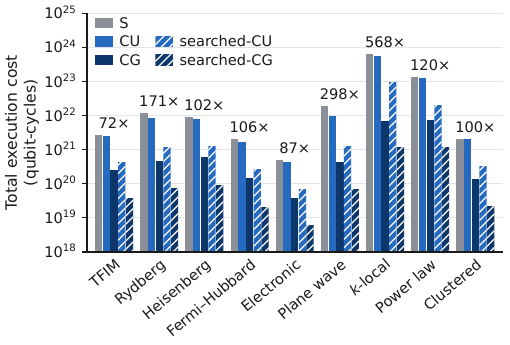}
 \caption{Total execution cost of the five workflows for each Hamiltonian at $N=12$. The number above \B is its cost over \sMt, which costs $72\times$ (TFIM) to $568\times$ ($k$-local) less than \B.}
 \label{fig:end-to-end}
\end{figure}

\begin{table}[t]
 \centering
 \caption{Resource ratios between the workflows at $N=12$}
 \label{tab:results}
 \scriptsize
 \setlength{\tabcolsep}{2pt}
 \begin{tabular*}{\columnwidth}{@{\extracolsep{\fill}}lcccc@{}}
  \toprule
  & \B{}\,$\to$\,\Mo{} & \B{}\,$\to$\,\Mt{} & \Mt{}\,$\to$\,\sMt{} & \B{}\,$\to$\,\sMt{}\\
  \midrule
  Trotter steps & 1.12 (1.00--1.75) & 13.4 (7.6--48) & 0.86 (0.80--0.89) & 11.5 (6.7--41)\\
  $T$ gates & 1.19 (1.05--1.98) & 16.4 (9.4--60) & 0.73 (0.66--0.80) & 12.0 (6.8--45)\\
  Volume per shot & 1.24 (1.05--2.06) & 21.6 (10.8--93) & 0.62 (0.57--0.67) & 13.3 (6.8--53)\\
  Shots & 1.00 & 1.00 & 10.7 (10.3--11.1) & 10.7 (10.3--11.1)\\
  Total cost & 1.24 (1.05--2.06) & 21.6 (10.8--93) & 6.6 (6.1--7.2) & 142 (72--568)\\
  \bottomrule
 \end{tabular*}\\[3pt]
 \parbox{\columnwidth}{\footnotesize\raggedright Each cell is the first workflow's value over the second's: above one, the second workflow needs less. Geometric mean over the nine Hamiltonians (smallest--largest).}
\end{table}

Fig.~\ref{fig:end-to-end} shows the total execution cost of the five workflows at $N=12$, and Table~\ref{tab:results} the ratios between them.

\paragraph{Concolic observable estimates and unitary error bounds, with the global budget search} (\B to \sMt) This illustrates the best case scenario where both errors can be concretely estimated or bounded.
In total, \sMt costs $142\times$ less than \B in geometric mean ($72\times$ to $568\times$). The factor is the product of $13.3\times$ less volume per shot and $10.7\times$ fewer shots. Therefore \sMt is more than $70\times$ cheaper than \B on each of the nine Hamiltonians at $N=12$.

\paragraph{Concolic estimates under the equal split (\B to \Mt)}
Both workflows use the equal split, so they take the same number of shots. \Mt costs $21.6\times$ less than \B in geometric mean ($10.8\times$ to $93\times$). The Trotter layer gives $13.4\times$ fewer steps. The $T$ gates fall $16.4\times$ and the volume per shot $21.6\times$ (Table~\ref{tab:results}). Both exceed $13.4\times$ mostly because each of the fewer rotations and $T$~gates gets a larger piece of its layer's share. The synthesis and magic layers add a few percent on their own (Fig.~\ref{fig:per-stage}(b),~(c)).

\paragraph{Global budget search (\Mt to \sMt)}
The global budget search lowers the cost by a further $6.6\times$ ($6.1\times$ to $7.2\times$). It gives sampling 80\% to 83\% of $\eacc$ instead of 25\%. The Trotter layer keeps 11\% to 14\%, and the synthesis and magic layers 1\% to 6\% each. The budget goes where the cost reacts most to it (Section~\ref{sec:global}). The larger sampling share cuts the shots $10.7\times$. The other three shares shrink, which means more Trotter steps and more $T$ gates, so the volume per shot grows $1.6\times$. For TFIM, the shots fall from $1.2{\times}10^{8}$ to $1.1{\times}10^{7}$, while the Trotter steps rise from 22 to 25. Fewer shots outweigh the larger circuit for every Hamiltonian.

\begin{figure*}[t]
 \centering
 \begin{minipage}[b]{0.6\textwidth}
  \centering
  \includegraphics[width=\linewidth]{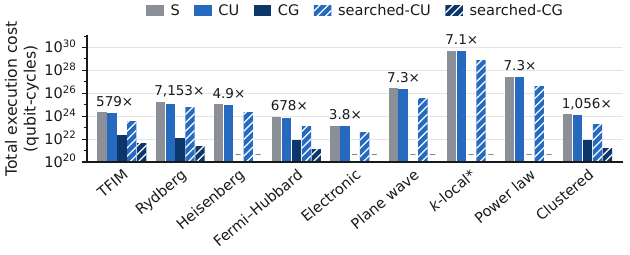}
 \end{minipage}\hfill
 \begin{minipage}[b]{0.385\textwidth}
  \centering\footnotesize
  \setlength{\tabcolsep}{2.2pt}
  \begin{tabular*}{\linewidth}{@{\extracolsep{\fill}}lrrrrrr@{}}
   \toprule
   & \multicolumn{2}{c}{Trotter steps} & \multicolumn{4}{c}{Cost of \B{} over}\\
   \cmidrule(lr){2-3}\cmidrule(l){4-7}
   & & & \multicolumn{2}{c}{equal split} & \multicolumn{2}{c}{searched}\\
   \cmidrule(lr){4-5}\cmidrule(l){6-7}
   & \B & \Mt & \Mo & \Mt & \Mo & \Mt\\
   \midrule
   TFIM & 14,048 & 297 & 1.17 & 95 & 6.6 & 579\\
   Rydberg & 33,587 & 89 & 1.53 & 1,484 & 2.9 & 7,153\\
   Heisenberg$^{\dagger}$ & 31,241 & -- & 1.08 & -- & 4.9 & --\\
   Fermi--Hubbard & 12,487 & 238 & 1.17 & 110 & 6.8 & 678\\
   Electronic$^{\dagger}$ & 3,356 & -- & 1.07 & -- & 3.8 & --\\
   Plane wave$^{\ddagger}$ & 71,916 & -- & 1.09 & -- & 7.3 & --\\
   $k$-local$^{\ddagger *}$ & 5,205,184 & -- & 1.10 & -- & 7.1 & --\\
   Power law$^{\dagger}$ & 44,196 & -- & 1.05 & -- & 7.3 & --\\
   Clustered & 6,578 & 83 & 1.18 & 193 & 7.2 & 1,056\\
   \bottomrule
  \end{tabular*}
  \vspace{4pt}
 \end{minipage}
 \caption{Second-order compilation at $N=100$: total execution cost (left); Trotter steps and the cost of \B over each workflow (right). The number above \B is its cost over the cheapest of the other four. $^{\dagger}$The acceptance check rejects the estimate. $^{\ddagger}$No family of smaller sizes to predict from. In both cases \Mt falls back to the symbolic bound, that is, to \Mo. $^{*}$$R_Z$ tolerances to $10^{-16}$.}
 \label{fig:n100}
\end{figure*}

\paragraph{Symbolic observable and concolic unitary bounds (\B to \Mo{})} This illustrates the generic case where observable error cannot be estimated. \Mo keeps the symbolic Trotter bound, so its step count stays close to that of \B. With the concolic synthesis bound and the factory mix, \Mo costs $1.24\times$ less than \B ($1.05\times$ to $2.06\times$; Table~\ref{tab:results}). With the global budget search, \sMo gains $8.1\times$ ($6.4\times$ to $15\times$), mostly through fewer shots. The concolic estimate is what separates \Mo from \Mt, a further $17.5\times$. At $N=100$ \Mo and \sMo gain $1.15\times$ and $5.7\times$ (Fig.~\ref{fig:n100}).

\paragraph{Scaling}
At $N=8$ \sMt gains $106\times$ over \B in geometric mean ($66\times$ to $302\times$). Above 14 qubits the Trotter layer of \Mt and \sMt relies on the size fit of Section~\ref{sec:state-dependent}. At $N=16$ and $N=20$ we tested \sMt on three Hamiltonians: TFIM, Rydberg and Fermi--Hubbard. For these three the gain of \sMt does not shrink with size: its geometric mean is $88\times$, $109\times$, $115\times$ and $130\times$ at $N=8$, 12, 16 and 20. As a check outside the compiler, we simulated the accepted circuits at the task's size. Each one stays within its Trotter share: the concrete error is 86\% to 98\% of it, against a target of 90\%, and 0.5\% to 8.6\% above the prediction. For the other six, we tested \sMo. These six still gain $5.7\times$ to $13.5\times$, mostly from the budget search.

\paragraph{Scaling to 100 qubits}
At $N=100$ we compile all nine Hamiltonians with the second-order formula (Fig.~\ref{fig:n100}). The concolic estimate is predicted from $N\le14$, and the acceptance check passes for four Hamiltonians: TFIM, Rydberg
and Fermi–Hubbard, and the clustered model. There \Mt needs 83 to 297 Trotter steps where \B needs 6,578 to 33,587, and costs $234\times$ less in geometric mean; \sMt costs $1{,}313\times$ less. From $N=20$ to $N=100$, with the same formula, the step count of \B grows $2.3\times$ to $2.4\times$ and that of \Mt by at most one step. Without the concolic estimate the gain is small: $1.15\times$ for \Mo and $5.7\times$ for \sMo in geometric mean over all nine, where \sB gains $5.4\times$. At $N=20$ we simulated the accepted second-order circuits: the concrete error is 88\% to 91\% of the Trotter share and 0.1\% to 1.1\% above the prediction. At $N=100$ the estimate cannot be checked by simulation; a fit  puts it at 90\% to 98\% of the share.

\paragraph{Ablation}
Where does the gain come from? At 12 qubits, \sMo gains $8.1\times$ over \B. The concolic estimate adds a further $18\times$. At 8 qubits we added the techniques one at a time. First, \Mo gains $1.3\times$ over \B: $1.17\times$ from the term order, $1.08\times$ from synthesis and $1.04\times$ from the factory mix. Second, the concolic estimate (\Mt) gains a further $12.3\times$. Its step saving splits in two (whole budget on the Trotter layer): $4.2\times$ from computing the exact Trotter error of the unitary (its spectral norm, computable at this size) instead of bounding it, and a further $2.2\times$ from the task's own state and observable. Third, the global budget search (\sMt) gains a further $6.6\times$. The concolic estimate of the Trotter error therefore gains most, and the budget search second most.

\paragraph{Global budget search on the static workflow}
While currently not used in practice, the global budget search can also be used within the existing symbolic bounding techniques used by \B. At $N=8$ \sB costs $7.0\times$ less than \B. Against this stronger baseline, \sMt still gains $15\times$.

\section{Discussion}
\label{sec:disc}

To our knowledge, due to lack of awareness in the downstream compilation workflow, compilation workflows for Hamiltonian time evolution budget only  Trotter unitary error. Our study indicates that tracking this error within  downstream compilation layers can lead to significant performance improvements. Searching the budget split end to end leads to sometimes longer programs, but a much lower shot count.
We believe our approach generalizes well enough, across Hamiltonians, observables as well as quantum hardware (QEC implementations, surgery). The symbolic observable error and concolic unitary error estimation can be applied to any problem and any input.

We have demonstrated improvement for single observable and product initial state problems. Some other initial states may require a different fit for the concolic observable error estimate, e.g. a critical ground state may require an algebraic (power-law) fit instead of an exponential fit.

\section{Related Work}
\label{sec:related}
\paragraph{Product formulas and Trotter error}
The symbolic Trotter bound of \B is the commutator bound of Childs et al.~\cite{childs2019trotter}. Earlier, Childs et al.~\cite{childs2018toward} found such bounds loose and used an empirical estimate instead. They simulate systems of 5 to 12 qubits and extrapolate the required step count with a power-law fit. Their estimate is for the spectral-norm error of the unitary and has no guarantee. Ours is the error of the task's own initial state and observable, computed exactly up to 14 qubits. Above that it is also an estimate, and \Mt falls back to the symbolic bound unless the acceptance check passes. The term order also changes the Trotter error~\cite{tranter2019ordering} and the gate count~\cite{li2022paulihedral}. \Mo and \Mt search it.

\paragraph{State- and observable-dependent error}
Symbolic bounds hold for every state and observable. Locality, through Lieb--Robinson bounds~\cite{lieb1972finite,nachtergaele2006lieb}, lowers the cost for lattice Hamiltonians~\cite{haah2018quantum,tran2019locality,childs2019trotter}. The error of a given input can be far below the worst case: for local observables~\cite{heyl2019quantum}, near-thermal dynamics~\cite{chen2025commutant,chertkov2026robustness}, low-energy states~\cite{sahinoglu2021hamiltonian} and random inputs~\cite{zhao2022hamiltonian,chen2024averagecase}. These works explain or bound the effect. \Mt uses it to set the Trotter step count, and locality explains why small systems can predict larger ones (Section~\ref{sec:state-dependent}).

\paragraph{Synthesis and magic states}
Direct $U_3$ synthesis~\cite{weidenCyclosynth} costs about the $T$ count of one $R_Z$ rotation~\cite{ross2014synthesis,kliuchnikov2016practical}, which motivates Non-Clifford Fusion~\cite{li2025fusion}. Compilers bound a circuit by the sum of the requested tolerances. \Mo sums the concrete errors of 8-qubit blocks instead. Resource estimators~\cite{litinski2018surface,litinski2019distillation,fowler2018low,harrigan2024qualtran} give every $T$ gate the same magic-state fidelity. A concurrent proposal provisions factories for a total $T$-error budget and, at run time, re-divides the unspent budget over the remaining $T$ gates~\cite{poster2026gappriced}; the factory mix of \Mo is a compile-time allocation under the same kind of budget.

\begin{table}[t]
 \centering
 \caption{Error budget allocation in prior work and here}
 \label{tab:allocators}
 \scriptsize
 \setlength{\tabcolsep}{2.5pt}
 \begin{tabular}{@{}>{\raggedright\arraybackslash}p{1.66cm}>{\raggedright\arraybackslash}p{1.28cm}>{\raggedright\arraybackslash}p{1.85cm}>{\raggedright\arraybackslash}p{1.09cm}>{\raggedright\arraybackslash}p{1.85cm}@{}}%
 \toprule
 Work & Starts from & Budget shares & Split & Cost; estimator \\
 \midrule
 Beverland et~al.~\cite{beverland2022assessing} & compiled circuit & logical, distillation, synthesis & a third each & qubits, runtime; Azure QRE \\
 \addlinespace[2pt]
 Per-circuit tuning~\cite{forster2025randomforest,ronggon2026gametheoretic,ronggon2026metaheuristic} & compiled circuit & the same three & tuned per circuit & qubits $\times$ runtime; Azure QRE \\
 \addlinespace[2pt]
 Childs et al.~\cite{childs2018toward} & Hamiltonian & product formula, synthesis & a half each & CNOT, $T$ counts; no fault tolerance \\
 \addlinespace[2pt]
 This work & Hamiltonian, initial state, observable & sampling, Trotter, synthesis, magic & searched end to end (\sMt) & volume $\times$ shots; Qualtran \\
 \bottomrule
 \end{tabular}
\end{table}

\paragraph{Error budget allocation}
Beverland et al.~\cite{beverland2022assessing} split a program's error budget equally among logical failure, $T$-state distillation and rotation synthesis (Table~\ref{tab:allocators}). Three recent methods tune this split per circuit~\cite{forster2025randomforest,ronggon2026gametheoretic,ronggon2026metaheuristic} and report 15.6\% to 35\% less space-time cost than the uniform split. These allocators start from a compiled circuit and move budget among layers whose cost is logarithmic in the error. For a Hamiltonian, the Trotter layer comes first and carries most of the cost. Childs et al.~\cite{childs2018toward} include the Trotter error, but with a fixed split and no fault-tolerant layer. In \sMt the search covers all four shares, including Trotter and sampling, whose cost is a power law of the error. As a stand-in for a tuned split, \sB (\B with the global budget search) gains $7.0\times$ at 8 qubits, by moving budget to sampling (Section~\ref{sec:eval-end-to-end}). The costs in~\cite{beverland2022assessing,forster2025randomforest,ronggon2026gametheoretic,ronggon2026metaheuristic} come from the Azure estimator and ours from Qualtran, so numbers do not compare directly.

\section{Conclusion}
\label{sec:conclusion}
We presented concolic end-to-end error budgeting for fault-tolerant
Hamiltonian simulation. Concolic bounding mixes symbolic bounds with
concrete errors of the task's observable and of circuit blocks. At 12
qubits, \Mtl (\Mt) lowers the total execution cost of the \Bl baseline
(\B) by $21.6\times$. The global budget search (\sMt) adds a
further $6.6\times$. In total, \sMt gains $142\times$ (geometric means)
and more than $70\times$ on each of the nine
Hamiltonians. The symbolic Trotter bound is over three orders of
magnitude above the concrete observable error, and closing this gap
saves an order of magnitude in Trotter steps. Tighter synthesis bounds
save a few percent of the $T$ gates. Concolic unitary (\Mo), which keeps the symbolic Trotter bound, gains $1.24\times$ at 12 qubits and, with the budget search, $8.1\times$. The main limit: above 14 qubits
the Trotter error is an estimate, not a proven bound. At 16 and 20 qubits our check
accepts it for three of the nine Hamiltonians, and the other six then
gain $5.7\times$ to $13.5\times$.

\section*{AI Disclosure}
AI has been used in writing the compiler workflow and editing the paper draft for grammar.
\begin{acks}

\end{acks}

\label{end-of-body}%

\bibliographystyle{ACM-Reference-Format}
\bibliography{refs}

\appendix
\section{Error-Composition Lemmas}
\label{app:lemmas}
Section~\ref{sec:coneb} measures every approximation of a unitary by its worst-case error over all input states and the noisy logical stage by its channel error. Formally, for unitaries $V$ and $W$, the \emph{spectral distance} is
\begin{equation}
 \delta(V,W)=\min_{\phi\in[0,2\pi)}\lVert V-e^{i\phi}W\rVert_2,
 \label{eq:spectral-distance}
\end{equation}
where $\lVert\cdot\rVert_2$ is the spectral norm and the minimization removes the unobservable global phase; Trotter bounds~\cite{childs2019trotter}, stated for $\lVert V-W\rVert_2\geq\delta(V,W)$, also certify $\delta$. For quantum channels $\Phi$ and $\Psi$, the \emph{half diamond distance} is
\begin{equation}
 \begin{aligned}
 d_\diamond(\Phi,\Psi)
 &=\tfrac{1}{2}\lVert\Phi-\Psi\rVert_\diamond\\
 &=\tfrac{1}{2}\sup_{\rho_{AR}}
 \left\lVert[(\Phi-\Psi)\otimes\mathcal{I}_R](\rho_{AR})\right\rVert_1,
 \end{aligned}
 \label{eq:channel-distance}
\end{equation}
where the supremum is over density operators on the input $A$ and a reference $R$ of the same dimension and $\mathcal{I}_R$ is the identity channel~\cite{watrous2018theory}; unlike $\delta$, it also measures stochastic logical failures.

Section~\ref{sec:coneb} composes the stage errors with four facts, which we state and prove here. The first relates the two distances of Eqs.~\eqref{eq:spectral-distance} and~\eqref{eq:channel-distance}.

\begin{lemma}[Spectral distance bounds channel distance]
\label{lem:spectral-diamond}
For unitaries $V,W$ with channels $\mathcal{V}(\rho)=V\rho V^\dagger$ and $\mathcal{W}(\rho)=W\rho W^\dagger$, $d_\diamond(\mathcal{V},\mathcal{W})\leq\delta(V,W)$.
\end{lemma}
\begin{proof}
Fix $\phi$ and let $\Delta=V-e^{i\phi}W$. For any $\rho_{AR}$, $V\rho V^\dagger-W\rho W^\dagger =\Delta\rho V^\dagger+e^{i\phi}W\rho\Delta^\dagger$ (tensoring with $\mathcal{I}_R$ is implicit), and each term has trace norm at most $\lVert\Delta\rVert_2\lVert\rho\rVert_1=\lVert\Delta\rVert_2$. Hence $\lVert\mathcal{V}-\mathcal{W}\rVert_\diamond\leq2\lVert\Delta\rVert_2$; halve and minimize over $\phi$.
\end{proof}

The factor one half in Eq.~\eqref{eq:channel-distance} is what makes the two metrics compatible: with the unnormalized diamond norm the lemma would read $\lVert\mathcal{V}-\mathcal{W}\rVert_\diamond\leq2\delta(V,W)$, and a spectral budget of $\epsilon$ would only certify a diamond error of $2\epsilon$. With the half normalization, a spectral budget certifies the same number as a channel budget, and Lemma~\ref{lem:failure-probability} below shows that a failure probability also enters as the same number.

Three further facts turn each stage budget into a sum of nonnegative numbers, each computed on a small part of the circuit.

\begin{lemma}[Products of unitaries]
\label{lem:unitary-products}
If $V=V_m\cdots V_1$ and $W=W_m\cdots W_1$ with unitary factors, then $\delta(V,W)\leq\sum_{i=1}^m\delta(V_i,W_i)$. Factors acting on a subset of the qubits are padded with the identity, which leaves every spectral norm unchanged.
\end{lemma}
\begin{proof}
Choose $\phi_i$ attaining $\delta(V_i,W_i)$ and set $\phi=\sum_i\phi_i$. Telescoping, $V-e^{i\phi}W=\sum_{i} \bigl(e^{i\sum_{j>i}\phi_j}W_m\cdots W_{i+1}\bigr) (V_i-e^{i\phi_i}W_i)\bigl(V_{i-1}\cdots V_1\bigr)$, and each summand has spectral norm $\delta(V_i,W_i)$ because the outer factors are unitary. The minimum over $\phi$ is at most this value.
\end{proof}

\begin{lemma}[Compositions of channels]
\label{lem:channel-compositions}
If $\Phi=\Phi_m\circ\cdots\circ\Phi_1$ and $\Psi=\Psi_m\circ\cdots\circ\Psi_1$ are compositions of completely positive trace-preserving maps, then $d_\diamond(\Phi,\Psi)\leq\sum_{i=1}^md_\diamond(\Phi_i,\Psi_i)$.
\end{lemma}
\begin{proof}
Telescope as above and use that composing a map with a completely positive trace-preserving map on either side does not increase its diamond norm~\cite{watrous2018theory}.
\end{proof}

\begin{lemma}[Stochastic faults]
\label{lem:failure-probability}
Suppose an operation with ideal channel $\Phi$ is implemented as $\Psi=(1-p)\Phi+p\Phi'$, where $\Phi'$ is a completely positive trace-preserving map describing the faulty outcome. Then $d_\diamond(\Phi,\Psi)=p\,d_\diamond(\Phi,\Phi')\leq p$. If the ideal operation is unitary and the fault is a nonidentity logical Pauli applied after it, $\Phi'=\mathcal{P}\circ\Phi$, then $d_\diamond(\Phi,\Psi)=p$.
\end{lemma}
\begin{proof}
$\Phi-\Psi=p(\Phi-\Phi')$, and the half diamond distance between two channels is at most one. For unitary $\Phi$, $d_\diamond(\Phi,\mathcal{P}\circ\Phi)=d_\diamond(\mathcal{I},\mathcal{P})$ by unitary invariance, and a nonidentity Pauli $P$ has eigenvalues $\pm1$, so an equal superposition $\lvert\psi\rangle$ of a $+1$ and a $-1$ eigenvector satisfies $\langle\psi\rvert P\lvert\psi\rangle=0$; the outputs $\lvert\psi\rangle$ and $P\lvert\psi\rangle$ are then orthogonal pure states at trace distance one, so this distance is one and the bound is attained. (In general the half diamond distance between unitary channels is $\sqrt{1-r^2}$, where $r$ is the distance from the origin to the convex hull of the eigenvalues of $V^\dagger W$~\cite{watrous2018theory}; here that hull is $[-1,1]$ and $r=0$.)
\end{proof}

Lemma~\ref{lem:unitary-products} applied to the $r$ identical steps of the product-formula evolution $U_{\mathrm{PF}}=S_p(t/r)^r$ gives the Trotter bound $\delta(U,U_{\mathrm{PF}})\leq r\,\delta\!\left(e^{-iHt/r},S_p(t/r)\right) \leq r\,C_p(t/r)^{p+1}$ behind Eq.~\eqref{eq:step-count}, and applied to the steps and their blocks it shows that the measured sum of Eq.~\eqref{eq:block-sum} bounds the synthesis error; Lemmas~\ref{lem:channel-compositions} and~\ref{lem:failure-probability} give Eq.~\eqref{eq:logical-sum}. That sum is tight to first order in the fault probabilities under a stochastic Pauli fault model: by Lemma~\ref{lem:failure-probability} each $T$-gate summand is exactly the half diamond distance of its own fault and each step summand bounds it through $p_{\mathrm{LS}}$, whereas the sum itself is a union bound rather than an equality, because the exact distance of the composition is at most the probability that at least one of the $N_T+N_{\mathrm{LS}}$ faults occurs, $1-\prod_i(1-p_i)\leq\sum_ip_i$, which lies no more than $(\sum_ip_i)^2\leq\emagic^2$ below the sum, and is smaller still when faults at different locations cancel.

\section{Benchmark Hamiltonians}
\label{app:hamiltonians}
Each benchmark Hamiltonian is represented as a real weighted sum of Pauli strings, $H=\sum_\gamma c_\gamma P_\gamma$. Below, qubits are indexed from $0$ to $N-1$, $\sigma_j^X=X_j$, $\sigma_j^Y=Y_j$, and $\sigma_j^Z=Z_j$; identities on other qubits are implicit. We omit constant identity terms, which contribute only a global evolution phase, and use open chains unless stated otherwise. Every expansion below was checked numerically against an independent construction from the physical definition at $N\leq8$. For the fermionic models, orbital $p$ is qubit $p$, the occupation operator is $n_p=a_p^\dagger a_p=(I-Z_p)/2$ so that $|0\cdots0\rangle$ is the vacuum, and the Jordan--Wigner transformation gives $a_p^\dagger a_q+a_q^\dagger a_p=\tfrac12(P_{pq}^X+P_{pq}^Y)$ for $p<q$ with the Pauli strings
\begin{equation}
 P_{ij}^{\alpha}
 =\sigma_i^\alpha
  \left(\prod_{k=i+1}^{j-1}Z_k\right)\sigma_j^\alpha,
 \qquad i<j,\quad\alpha\in\{X,Y\}.
 \label{eq:jw-pauli-strings}
\end{equation}
The intermediate product is the identity for adjacent orbitals.

\textit{(1) Transverse-field Ising model (TFIM).} The open-chain transverse-field Ising Hamiltonian is
\begin{equation}
 H_{\mathrm{TFIM}}
 =-J\sum_{j=0}^{N-2}Z_jZ_{j+1}
  -h\sum_{j=0}^{N-1}X_j.
 \label{eq:benchmark-tfim}
\end{equation}
All experiments use $J=h=1$.

\textit{(2) Rydberg atom chain.} The chain Hamiltonian is~\cite{bernien2017rydberg} $H_{\mathrm{Ryd}}=\frac{\Omega}{2}\sum_jX_j-\Delta\sum_jn_j +\sum_{0\leq i<j<N}v_{ij}\,n_in_j$, with unit lattice spacing and the blockade radius $R_b$ defined by $C_6/R_b^6=\Omega$, so that $v_{ij}=\Omega(R_b/|i-j|)^6$ over all pairs. Expanding the occupation operators $n_j=(I-Z_j)/2$ gives
\begin{equation}
 \begin{aligned}
 H_{\mathrm{Ryd}}
 &=\frac{\Omega}{2}\sum_{j=0}^{N-1}X_j
   +\sum_{j=0}^{N-1}
    \left(\frac{\Delta}{2}-\frac14\sum_{i\ne j}v_{ij}\right)Z_j\\
 &\quad+\frac14\sum_{0\leq i<j<N}v_{ij}Z_iZ_j,
 \qquad v_{ij}=\Omega\left(\frac{R_b}{|i-j|}\right)^6.
 \end{aligned}
 \label{eq:benchmark-rydberg}
\end{equation}
All experiments use $\Omega=1$, $\Delta=0.1$, and $R_b=1.5$.

\textit{(3) Isotropic Heisenberg model.} The open-chain Hamiltonian is
\begin{equation}
 H_{\mathrm{Heis}}
 =J\sum_{j=0}^{N-2}\sum_{\alpha\in\{X,Y,Z\}}
       \sigma_j^\alpha\sigma_{j+1}^\alpha.
 \label{eq:benchmark-heisenberg}
\end{equation}
All experiments use $J=1$.

\textit{(4) Spinful Fermi--Hubbard chain.} The model is $H=-t_{\mathrm{hop}}\sum_{\langle i,j\rangle,\sigma} (a_{i\sigma}^\dagger a_{j\sigma}+\mathrm{h.c.}) +U_{\mathrm{H}}\sum_in_{i\uparrow}n_{i\downarrow} -\mu\sum_{i,\sigma}n_{i\sigma}$. With interleaved spin orbitals $(0{\uparrow},0{\downarrow}, 1{\uparrow},1{\downarrow},\ldots)$, so that the hopping partner of orbital $j$ is orbital $j+2$, the Jordan--Wigner transformation yields
\begin{equation}
 \begin{aligned}
 H_{\mathrm{FH}}
 &=-\frac{t_{\mathrm{hop}}}{2}\sum_{j=0}^{N-3}
       \left(P_{j,j+2}^X+P_{j,j+2}^Y\right)
       +\frac{\mu}{2}\sum_{j=0}^{N-1}Z_j\\
 &\quad+\frac{U_{\mathrm{H}}}{4}
       \sum_{s=0}^{\lfloor N/2\rfloor-1}
       \left(Z_{2s}Z_{2s+1}-Z_{2s}-Z_{2s+1}\right).
 \end{aligned}
 \label{eq:benchmark-hubbard}
\end{equation}
Here $N$ is the number of spin orbitals; for odd $N$, the final site has no down-spin orbital in the truncated chain. The omitted identity term is $(U_{\mathrm{H}}/4)\lfloor N/2\rfloor-(\mu/2)N$. All experiments use $t_{\mathrm{hop}}=1$, $U_{\mathrm{H}}=4$, and $\mu=0$.

\textit{(5) Synthetic electronic-structure chain.} The synthetic integral chain is the spinless open-chain model $H=-t_{\mathrm{e}}\sum_{j=0}^{N-2}(a_j^\dagger a_{j+1}+\mathrm{h.c.}) +\sum_{j=0}^{N-1}\xi_jn_j +V_{\mathrm{e}}\sum_{j=0}^{N-2}n_jn_{j+1}$, whose Pauli expansion is
\begin{equation}
 \begin{aligned}
 H_{\mathrm{ES}}
 &=-\frac{t_{\mathrm{e}}}{2}\sum_{j=0}^{N-2}
       (X_jX_{j+1}+Y_jY_{j+1})
       -\frac12\sum_{j=0}^{N-1}\xi_j Z_j\\
 &\quad+\frac{V_{\mathrm{e}}}{4}\sum_{j=0}^{N-2}
       (Z_jZ_{j+1}-Z_j-Z_{j+1}),\\
 \xi_j&=g\,\frac{j-(N-1)/2}{N-1},\qquad N\geq2.
 \end{aligned}
 \label{eq:benchmark-electronic}
\end{equation}
The on-site energies run linearly from $\xi_0=-g/2$ to $\xi_{N-1}=g/2$. All experiments use $t_{\mathrm{e}}=0.8$, $V_{\mathrm{e}}=0.5$, and $g=0.2$. The experiments use this synthetic family rather than a molecule-specific integral dataset.

\textit{(6) Spinless plane-wave-dual electronic structure.} This is the plane-wave dual-basis Hamiltonian of Babbush et al.~\cite{babbush2018plane}, also Eq.~(57) of~\cite{childs2019trotter}, with one spinless orbital per grid point. For the benchmark without nuclei (jellium),
\begin{equation}
 \begin{aligned}
 H_{\mathrm{PW}}
 &=\frac12\sum_{0\leq i<j<N}K_{ij}(P_{ij}^X+P_{ij}^Y)
       +\frac14\sum_{0\leq i<j<N}v_{ij}Z_iZ_j\\
 &\quad-\sum_{i=0}^{N-1}
       \left(\frac{K_{ii}}{2}+\frac14\sum_{j\ne i}v_{ij}\right)Z_i,
 \end{aligned}
 \label{eq:benchmark-plane-wave}
\end{equation}
where the coefficients are
\begin{equation}
 \begin{aligned}
 K_{ij}&=\frac{1}{2N}\sum_{\mathbf{k}}|\mathbf{k}|^2
       \cos[\mathbf{k}\cdot(\mathbf{r}_j-\mathbf{r}_i)],\\
 v_{ij}&=\frac{4\pi}{V_{\mathrm{cell}}}
       \sum_{\mathbf{k}\ne0}
       \frac{\cos[\mathbf{k}\cdot(\mathbf{r}_j-\mathbf{r}_i)]}
            {|\mathbf{k}|^2}.
 \end{aligned}
 \label{eq:benchmark-plane-wave-coefficients}
\end{equation}
The $\mathbf{r}_j$ lie on the regular $L_1\times L_2\times L_3$ orbital grid of a periodic cubic cell of volume $V_{\mathrm{cell}}$, with $N=L_1L_2L_3$ and the most balanced factorization of $N$ when it is not a cube. The momenta are the $N$ discrete Fourier-grid modes $\mathbf{k}=2\pi\mathbf{m}/V_{\mathrm{cell}}^{1/3}$ with $m_a\in\{-\lfloor L_a/2\rfloor,\ldots,\lceil L_a/2\rceil-1\}$; at $2\times2\times2$, $m_a\in\{-1,0\}$. The pair coefficient $v_{ij}$ includes both ordered-pair contributions of the underlying interaction. All experiments use $V_{\mathrm{cell}}=N$.

\textit{(7) Seeded $k$-local Pauli model.} The seeded model is
\begin{equation}
 H_{k\text{-local}}
 =\sum_{\substack{S\subseteq\{0,\ldots,N-1\}\\|S|=k}}
   \sum_{\alpha\in\{X,Y,Z\}}
   c_{S,\alpha}\prod_{j\in S}\sigma_j^\alpha.
 \label{eq:benchmark-k-local}
\end{equation}
The coefficients $c_{S,\alpha}$ are sampled independently and uniformly from $[-w,w]$ with a fixed seed; the model is all-to-all over every $k$-subset $S$ and is not a chain. The tested instance uses $k=2$, $w=1$, and seed $0$, so it consists of exactly $3\binom{N}{2}$ same-axis two-qubit terms ($84$ at $N=8$) with no single-qubit and no cross-axis terms.

\textit{(8) Power-law Heisenberg model with random fields.} The power-law Hamiltonian is
\begin{equation}
 H_{\mathrm{PL}}
 =J\sum_{0\leq i<j<N}\sum_{\alpha\in\{X,Y,Z\}}
     \frac{\sigma_i^\alpha\sigma_j^\alpha}{|i-j|^\eta}
   +\sum_{j=0}^{N-2}h_jZ_j.
 \label{eq:benchmark-power-law}
\end{equation}
Following Eq.~(156) of~\cite{childs2019trotter}, the random fields $h_j$ act on the first $N-1$ qubits only (the last qubit carries no field) and are drawn independently and uniformly from $[-1,1]$ with seed $0$. All experiments use $J=1$ and decay exponent $\eta=4$.

\textit{(9) Clustered Heisenberg chain.} This follows the clustered-Hamiltonian setting of Peng et al.~\cite{peng2020simulating} as used in~\cite{childs2019trotter}: every term acts on at most two qubits with spectral norm at most one. For consecutive two-site clusters $\{0,1\},\{2,3\},\ldots$ (a final single-site cluster when $N$ is odd), we partition the chain edges into within-cluster edges $E_{\mathrm{in}}=\{(2m,2m+1)\}$ and boundary edges $E_{\mathrm{bd}}=\{(2m+1,2m+2)\}$:
\begin{equation}
 \begin{aligned}
 H_{\mathrm{cl}}
 &=A+\sum_{\ell}B_\ell,\\
 A&=J_{\mathrm{c}}\sum_{(i,j)\in E_{\mathrm{in}}}
       \sum_{\alpha\in\{X,Y,Z\}}\sigma_i^\alpha\sigma_j^\alpha,\\
 B_\ell&=J_{\mathrm{c}}\sum_{\alpha\in\{X,Y,Z\}}
       \sigma_{i_\ell}^\alpha\sigma_{j_\ell}^\alpha,
       \quad(i_\ell,j_\ell)\in E_{\mathrm{bd}}.
 \end{aligned}
 \label{eq:benchmark-clustered}
\end{equation}
The two-group variant combines the boundary terms into $B=\sum_\ell B_\ell$. Each edge term $J_{\mathrm{c}}(XX+YY+ZZ)$ has eigenvalues $-3J_{\mathrm{c}}$ and $J_{\mathrm{c}}$, hence spectral norm $3|J_{\mathrm{c}}|$, so all experiments use $J_{\mathrm{c}}=1/3$. The target is the Heisenberg chain of Eq.~\eqref{eq:benchmark-heisenberg} scaled by one third; clustering specifies its decomposition. The Heisenberg and clustered workloads are therefore related, not independent interaction structures.

\textit{Initial states and observables.} TFIM and seeded $k$-local experiments start from $|0\cdots0\rangle$ and measure average $Z$ magnetization. Heisenberg, power-law, and clustered workloads start from $|0101\cdots\rangle$ and measure staggered $Z$. The Rydberg workload uses the same N\'eel state and staggered occupation. Fermi--Hubbard starts from a $1100$ charge-density-wave pattern and measures the density staggered by site, where orbitals $2s$ and $2s+1$ belong to site $s$. The synthetic electronic chain uses alternating occupation $1010\cdots$ and staggered occupation, while the plane-wave workload starts with the first $N/2$ orbitals occupied and measures the occupation imbalance between the two halves of the orbital list, because its number density is conserved. The observables of Table~\ref{tab:benchmarks} are
\begin{equation}
 \begin{aligned}
 M_Z&=\frac{1}{N}\sum_j Z_j,&
 M_Z^{\mathrm{s}}&=\frac{1}{N}\sum_j(-1)^j Z_j,\\
 n^{\mathrm{s}}&=\frac{1}{N}\sum_j(-1)^j n_j,&
 n^{\mathrm{s}}_{\mathrm{site}}&=\frac{1}{N}\sum_j(-1)^{\lfloor j/2\rfloor} n_j,\\
 n^{\mathrm{h}}&=\frac{1}{N}\sum_j s_j n_j,
 \end{aligned}
\end{equation}
with $s_j=1$ for $j<N/2$ and $s_j=-1$ otherwise. For even $N$, $\lVert n^{\mathrm{s}}\rVert_2=\lVert n^{\mathrm{h}}\rVert_2=1/2$, and $\lVert n^{\mathrm{s}}_{\mathrm{site}}\rVert_2=1/2$ when $N$ is a multiple of four ($1/2+1/N$ for $N\equiv2\pmod 4$, where the $(+,+,-,-)$ sign pattern does not close and an identity term survives); $M_Z$ and $M_Z^{\mathrm{s}}$ have norm one. These norms enter Eq.~\eqref{eq:total-budget} through the factor $2\lVert O\rVert$, which converts the unitary-level shares $\esyn$ and $\emagic$ into errors of the expectation value.

\section{Size Convergence of the Trotter Error at Fixed Time}
\label{app:size-convergence}
This appendix proves Lemma~\ref{lem:size-convergence}, which bounds the change of the Trotter error of a local observable when the chain is lengthened at fixed evolution time.

\paragraph{Setting}
Sites are integers, and a chain $\Lambda$ is a finite interval of $\mathbb{Z}$ with end sites $\partial\Lambda$. A fixed family of Pauli terms $h_X$, indexed by intervals $X\subset\mathbb{Z}$, defines $H_\Lambda=\sum_{X\subset\Lambda}h_X$. A fixed partition of the family into groups $\mathcal{F}_g$ defines $H_{g,\Lambda}=\sum_{X\subset\Lambda,\,X\in\mathcal{F}_g}h_X$, and one step is
\begin{equation}
 S_{p,\Lambda}(\Delta t)=\prod_{i=1}^{L}e^{-if_i\Delta t\,H_{g_i,\Lambda}},
 \qquad
 \kappa=\sum_{i=1}^{L}\lvert f_i\rvert,
 \label{eq:sc-step}
\end{equation}
where the labels $g_i$ and coefficients $f_i$ are set by the formula alone. The coefficients of each group sum to one, so $\kappa\geq1$. For an initial state $\psi_\Lambda$, an observable $O$ supported on $S$, and $t_k=k\Delta t$, the error and its envelope up to $t=r\Delta t$ are
\begin{equation}
 \begin{aligned}
 \delta\langle O\rangle_\Lambda(t_k)
 &=\langle\psi_\Lambda|S_{p,\Lambda}^{\dagger k}\,O\,S_{p,\Lambda}^{k}|\psi_\Lambda\rangle\\
 &\quad-\langle\psi_\Lambda|e^{iH_\Lambda t_k}Oe^{-iH_\Lambda t_k}|\psi_\Lambda\rangle,\\
 E_\Lambda(t;\Delta t)&=\max_{0\leq k\leq r}\lvert\delta\langle O\rangle_\Lambda(t_k)\rvert.
 \end{aligned}
 \label{eq:sc-error}
\end{equation}
We write $R=d(S,\partial\Lambda)$ and $B_w(S)$ for the sites within distance $w$ of $S$.

\paragraph{Assumptions}
(A1)~Every term has $\operatorname{diam}X\leq a$ and $\lVert h_X\rVert_2\leq J_0$, and every site lies in the intervals of at most $z$ terms. (A2)~$S$ is a fixed interval and $\lVert O\rVert_2\leq1$. (A3)~For $P=B_R(S)$, the reduced density matrices $\rho_P$ and $\rho'_P$ of $\psi_\Lambda$ and $\psi_{\Lambda'}$ on $P$ satisfy $\lVert\rho_P-\rho'_P\rVert_{\mathrm{tr}}\leq\delta_P$, where $\lVert\cdot\rVert_{\mathrm{tr}}$ is the trace norm. Product states whose site factors are fixed to the lattice give $\delta_P=0$.

\begin{lemma}[Size convergence at fixed time]
\label{lem:size-convergence}
Under (A1)--(A3) there are constants $c,v,\mu>0$, depending only on $a$, $J_0$, and $z$, such that for chains $S\subset\Lambda\subset\Lambda'$ and every $\Delta t=t/r$,
\begin{equation}
 \begin{aligned}
 \bigl\lvert E_\Lambda(t;\Delta t)-E_{\Lambda'}(t;\Delta t)\bigr\rvert
 &\leq\max_{k\leq r}\bigl\lvert\delta\langle O\rangle_\Lambda(t_k)-\delta\langle O\rangle_{\Lambda'}(t_k)\bigr\rvert\\
 &\leq4c\,e^{-\mu(R-a-\kappa vt)}+\delta_P\,\varepsilon_P(t).
 \end{aligned}
 \label{eq:sc-main}
\end{equation}
Here $\varepsilon_P(t)=\max_{k\leq r}\lVert O^{\mathrm c}_P(t_k)-O^{\mathrm e}_P(t_k)\rVert_2\leq2$, with $O^{\mathrm c}_P(t_k)=S_{p,P}^{\dagger k}OS_{p,P}^{k}$ and $O^{\mathrm e}_P(t_k)=e^{iH_Pt_k}Oe^{-iH_Pt_k}$ the observable evolved with the terms inside $P$ only.
\end{lemma}
\begin{proof}
Both terms of $\delta\langle O\rangle_\Lambda$ evolve $O$ with a generator $K_\Lambda(u)=\sum_{X\subset\Lambda}c_X(u)h_X$, where $c_X(u)\in\{-1,0,1\}$ is fixed by the group of $X$. The exact evolution has $c_X=1$ for a duration $t_k$. The circuit applies $\operatorname{sgn}(f_i)H_{g_i,\Lambda}$ for durations $\lvert f_i\rvert\Delta t$, a total duration of $\kappa t_k$. Let $U_\Lambda(u)$ be the propagator of $K_\Lambda$ and $A_\Lambda(u)=U_\Lambda(u)^\dagger AU_\Lambda(u)$. For generators of this form on any interval, the Lieb--Robinson bound~\cite{lieb1972finite,nachtergaele2006lieb} gives constants $C,v,\mu>0$, depending only on $a$, $J_0$, and $z$, with
\begin{equation}
 \begin{aligned}
 \bigl\lVert[A,B(u)]\bigr\rVert_2
 &\leq C\min(\lvert X_A\rvert,\lvert X_B\rvert)\lVert A\rVert_2\lVert B\rVert_2\\
 &\quad\times e^{-\mu(d(X_A,X_B)-v\lvert u\rvert)}
 \end{aligned}
 \label{eq:sc-lr}
\end{equation}
for $A$ and $B$ supported on $X_A$ and $X_B$. Its proof uses the generator only through the time integral of the local interaction strength, so it applies to piecewise-constant generators~\cite{nachtergaele2019quasi}.

If $R\leq a$, the right-hand side of Eq.~\eqref{eq:sc-main} is at least $4$, which bounds the middle term because $\lvert\delta\langle O\rangle\rvert\leq2$. Let $R>a$ and $P=B_R(S)\subset\Lambda$. The restricted generator $K_P(u)=\sum_{X\subset P}c_X(u)h_X$ and its propagator $U_P$ are the same for $\Lambda$ and $\Lambda'$. With $B(s)=U_P(u,s)^\dagger OU_P(u,s)$ and $U_P(u,s)=U_P(u)U_P(s)^\dagger$, differentiating $U_\Lambda(s)^\dagger B(s)U_\Lambda(s)$ in $s$ gives
\begin{equation}
 \begin{aligned}
 \lVert O_\Lambda(u)-O_P(u)\rVert_2&\leq\int_0^u\bigl\lVert[D(s),B(s)]\bigr\rVert_2\,ds,\\
 D(s)&=\sum_{X\subset\Lambda,\,X\not\subset P}c_X(s)h_X.
 \end{aligned}
 \label{eq:sc-duhamel}
\end{equation}
Every term of $D$ has $d(X,S)\geq R+1-a\geq1$, and at most $2z$ terms have $d(X,S)=d$ for each $d$. Equation~\eqref{eq:sc-lr} with $\min(\lvert X\rvert,\lvert S\rvert)\leq a+1$, summed over $d$ and integrated over $s$, gives
\begin{equation}
 \begin{aligned}
 \lVert O_\Lambda(u)-O_P(u)\rVert_2&\leq c\,e^{-\mu(R-a-vu)},\\
 c&=\max\!\left\{1,\frac{2zC(a+1)J_0}{\mu v(1-e^{-\mu})}\right\},
 \end{aligned}
 \label{eq:sc-local}
\end{equation}
and the same bound holds on $\Lambda'$. With $u=\kappa t_k$ for the circuit and $u=t_k$ for the exact evolution, $O_P(u)$ is $O^{\mathrm c}_P(t_k)$ and $O^{\mathrm e}_P(t_k)$, respectively. Write $\delta\langle O\rangle_\Lambda(t_k)$ as the expectation value of $O^{\mathrm c}_\Lambda-O^{\mathrm e}_\Lambda$, the same two operators evolved on all of $\Lambda$, and replace each operator by its restriction to $P$. The difference between the chains becomes $\operatorname{tr}[(\rho_P-\rho'_P)(O^{\mathrm c}_P-O^{\mathrm e}_P)]$ plus four remainders, one for each operator on each chain. The first term is at most $\delta_P\,\varepsilon_P(t)$ by H\"older's inequality and (A3). By Eq.~\eqref{eq:sc-local}, each remainder is at most $c\,e^{-\mu(R-a-v\kappa t_k)}$, since $t_k\leq\kappa t_k$. Adding these bounds and using $t_k\leq t$ gives the second inequality of Eq.~\eqref{eq:sc-main}. The first holds because two maxima over the same times differ by at most the largest difference of their arguments.
\end{proof}

\end{document}